# Finite-field molecular dynamics with machine-learning force fields: atomic-scale insights into the electric-field response of ferroelectrics and other dielectrics

Ryotaro Sahashi[1], Po-Yen Chen[1], and Teruyasu Mizoguchi[1,2]*

[1] *Department of Materials Engineering, The University of Tokyo, Bunkyo, Tokyo 113-8656, Japan*

[2] *Institute of Industrial Science, The University of Tokyo, Meguro, Tokyo 153-8505, Japan*

*E-mail: teru@iis.u-tokyo.ac.jp

The electrical response of ferroelectrics and other dielectrics reflects how atoms move collectively under an applied field. Understanding this motion is essential to explaining why materials respond differently and how their properties can be controlled. This review summarizes recent advances in finite-field molecular dynamics using machine-learning force fields. The method connects macroscopic polarization changes with the evolution of local structures across the spatial and temporal scales of collective motion. Focusing on ferroelectrics with distinct crystal structures, we show how atomic trajectories reveal where polarization reversal begins, how it propagates, and which local motions contribute to the dielectric response. Comparing trajectories across structures and conditions helps identify the structural features that control these responses. Finally, we consider how this approach, when integrated with atomically resolved experiments and materials informatics, can address a broader range of phenomena and help guide the development of designed materials with desired properties.

# 1. Introduction: understanding ferroelectrics from atomic motion under electric fields

With the rapid spread of artificial intelligence (AI), the growing electric power required for information processing has become a societal challenge. The annual electricity consumption of data centers worldwide is projected to nearly double, from 485 TWh in 2025 to approximately 950 TWh in 2030, accounting for about 3% of global electricity demand.[1] The energy consumption of information processing arises not only from computation itself but also from the repeated data transfer between memory and processing units.[2,3] For this reason, low-power information retention and in-memory computing, in which computation is performed within the memory, are being actively investigated.[4]

Ferroelectrics are functional materials for realizing these technologies. The spontaneous polarization of a ferroelectric can be reversed by an external electric field and is retained after the field is removed. This property enables nonvolatile memories that store information as the direction of polarization.[5–8] Ferroelectric transistors and tunnel junctions, in which the electrical conduction of a device is controlled by the polarization state, are also under active study.[9,10] Furthermore, artificial synapses based on ferroelectric transistors and memory devices supporting both learning and inference have been reported.[11,12] Understanding the electric-field response of ferroelectrics thus leads to an understanding of how devices that write, retain, and process information operate, in terms of the phenomena occurring inside the material.

In parallel with this expansion of applications, the range of materials exhibiting ferroelectricity has also broadened. In addition to the perovskite-type oxide $BaTiO_3$ (BTO), ferroelectricity in $HfO_2$-based thin films was reported in 2011,[13] and research subsequently extended to $HfO_2$–$ZrO_2$ solid solutions.[14,15] In this review, $Hf_{0.5}Zr_{0.5}O_2$ is denoted as HZO. These materials are classified as ferroelectrics based on the fluorite-type structure. Moreover, polarization switching in $Al_{1-x}Sc_xN$ (ScAlN) was reported in 2019,[16] and wurtzite-type nitrides have since become an important research target.[17] Ferroelectricity has also been found in materials with a variety of other crystal structures.[18] As research extends to materials with different bonding and coordination environments, it becomes important to capture the response to electric fields in terms of concrete atomic motion.

The link between electric fields and atomic motion is not limited to polarization switching. The piezoelectric response, in which the electric field couples to strain, and the response of antiferroelectrics, in which antiparallel local polar displacements are reorganized by an electric field, can also be investigated from the same perspective. For example, for $PbZrO_3$, molecular dynamics (MD) simulations under applied electric fields relating the field-induced phase transition and double hysteresis loop to changes in local polarization have been reported.[19] Such work provides an entry point for extending analyses developed mainly for ferroelectrics to different types of electric-field response.

In the oxide and nitride ferroelectrics discussed in this review, changes in polarization arise from the relative displacements of atoms and the accompanying changes in the electron distribution.[20–23] Even if the structures before and after polarization switching are known, it is not uniquely determined which atoms move first along the way, in which direction they move, and how they cooperate with their surroundings. Moreover, the same macroscopic polarization change can involve different motions, such as rotation of local displacements, nucleation and growth of switching nuclei, and changes in the coordination environment. A region with a uniform polarization direction is called a domain, and its boundary is called a domain wall. By following atomic motion, one can distinguish processes such as the formation of a switching nucleus, a small region with a new polarization direction, and its subsequent growth, and thereby investigate the origin of the electrical response.

The time dependence and spatial progression of polarization switching are key issues for understanding the properties of ferroelectrics.[24,25] In addition to the $P-E$ curve, which represents the relation between the electric field $E$ and the polarization $P$, examining the transverse polarization and the local structure provides clues for capturing the states that appear during switching.[26] Recently, a study combining electron microscopy observations with atomistic simulations to analyze the structures appearing during switching in ScAlN has also been reported.[27] However, it is not easy to continuously obtain the three-dimensional trajectories of all atoms for local and transient changes. Computational approaches that complement this information are therefore important.

Structural and energetic analyses based on first-principles calculations have contributed to understanding the origin of ferroelectricity and the switching pathways. The nudged elastic band (NEB) method determines the minimum-energy path and barrier connecting specified initial and final states.[28,29] In contrast, the MD method computes the time evolution from the forces acting on the atoms and tracks how an ensemble of atoms at finite temperature responds to an electric field. Using ab initio MD (AIMD), in which interatomic forces are obtained from first-principles calculations at each time step, the finite-temperature structures and phase transitions of BTO[30] and electric-field-driven polarization switching in $HfO_2$ and ScAlN[31,32] have been studied. However, because AIMD solves the electronic structure at every step, treating large systems over long times and comparing many electric-field and stress conditions require substantial computational resources.

Machine-learning force fields (MLFFs) make it possible to extend these temporal and spatial scales. An MLFF learns energies and interatomic forces obtained from first-principles calculations and rapidly predicts them for new atomic configurations.[33–35] Advances in representations of local environments,[36,37] graph neural networks,[38] and models incorporating rotational symmetry[39,40] have established a foundation for extending interactions based on first-principles calculations to large-scale MD.[41–43] Furthermore, universal models trained on diverse materials have also been developed.[44–46] Such progress in computation and informatics for inorganic materials research is also summarized in a review by Mizoguchi.[47]

MD simulations under applied electric fields using MLFFs, referred to here as finite-field machine-learning MD (FF-MLMD), require a description not only of interatomic forces but also of the coupling between the electric field and atomic displacements. The Born effective charge (BEC) represents the change in polarization with respect to atomic displacement and is also related to the force exerted on atoms by an electric field.[21,48] Against the background of advances in methods for learning tensor quantities in accordance with symmetry,[49] Kutana et al. reported Equivar, which predicts BEC tensors from atomic configurations.[50] A method that consistently learns energy and electrical response with a differentiable model[51] and MACE-Field, which handles the electrical response of diverse inorganic materials,[52] have also been proposed. Since both interatomic interactions and electrical responses can now be described rapidly, the methods available for investigating atomic motion under electric fields are expanding.

FF-MLMD has already been used to investigate the atomic mechanisms of electrical responses in several materials. Linker et al. combined a neural-network force field with BEC-mediated electric-field forces to analyze polarization switching and changes in domain structure in $PbTiO_3$.[53] Falletta et al. used a model that consistently treats electrical response through differential relations to track the temperature and frequency dependence of hysteresis in BTO and the nucleation and growth of switching nuclei.[51] For antiferroelectric $PbZrO_3$, Shi et al. analyzed the double hysteresis loop and switching involving domains,[19] and Feng et al. combined in situ electron microscopy with FF-MLMD to examine a field-induced phase transition that proceeds through multiple intermediate states.[54] Studies that relate changes appearing in macroscopic curves to the time evolution of atomic configurations are thus expanding.

Descriptions linking electric fields and atoms are also advancing. Zhong et al. obtained electrical responses within the Latent Ewald Summation (LES) framework, which treats long-range interactions, and applied it to the hysteresis of $PbTiO_3$.[55] Stocco et al. used a machine-learned model that accounts for the multi-valued nature of the dipole in periodic systems to analyze field-driven lattice motion in $LiNbO_3$ and the electric-field response of water.[56] Furthermore, for $HfO_2$, analyses have been extended to continuous field-induced structural changes and oxygen transport,[57] switching involving interstitial dopants,[58] and the understanding of switching mediated by switching nuclei and domain walls.[59] These studies show that the value of FF-MLMD lies not merely in reproducing a single loop but in enabling investigation of the processes that give rise to the response.

Among these studies, this review focuses on the insights that our research group has obtained by applying FF-MLMD to the analysis of polar materials, including ferroelectrics, organized according to the applications to BTO, $HfO_2$ and HZO, and ScAlN. The focus is on what has been learned about switching pathways, domain formation, cooperativity among atoms, and dielectric response by relating $P-E$ curves to atomic trajectories.

Section 2 outlines the relationship to conventional atomistic analyses and explains the electric-field forces, the evaluation of polarization, and the workflow of calculation and analysis. Section 3 addresses perovskite-type BTO: starting from the reproduction of phase transitions by large-scale MD, it describes the intermediate states of switching that appear under electric fields and the changes in hysteresis loops with supercell size and stress, and then introduces the local orientation responsible for the dielectric response. Section 4 introduces the strain-dependent electrical response of fluorite-type $HfO_2$-based ferroelectrics and the cooperative coordination exchange of oxygen during switching. Section 5 separates the structural and bonding effects from the composition-dependent hysteresis of wurtzite-type ScAlN and discusses polarization switching through comparison with static barriers, displacement correlations among atoms, and analysis of local configurations. Up to Sect. 5, the insights obtained from FF-MLMD are presented with a focus on ferroelectrics. Section 6 presents preliminary applications to BTO and titanite $CaTiSiO_5$ based on the LDA, showing the extent to which experiments could be reproduced as well as the remaining limitations in reproducing phase-transition temperatures and weak polarization responses. Section 7 reviews these results and discusses the prospects for extension to complex material microstructures and interfaces, universal models handling electrical response and materials exploration, and applications to electric-field responses beyond ferroelectrics. Through these discussions, we show what information tracking atomic motion under electric fields provides for understanding the functions of ferroelectrics, and how it connects to future materials research.

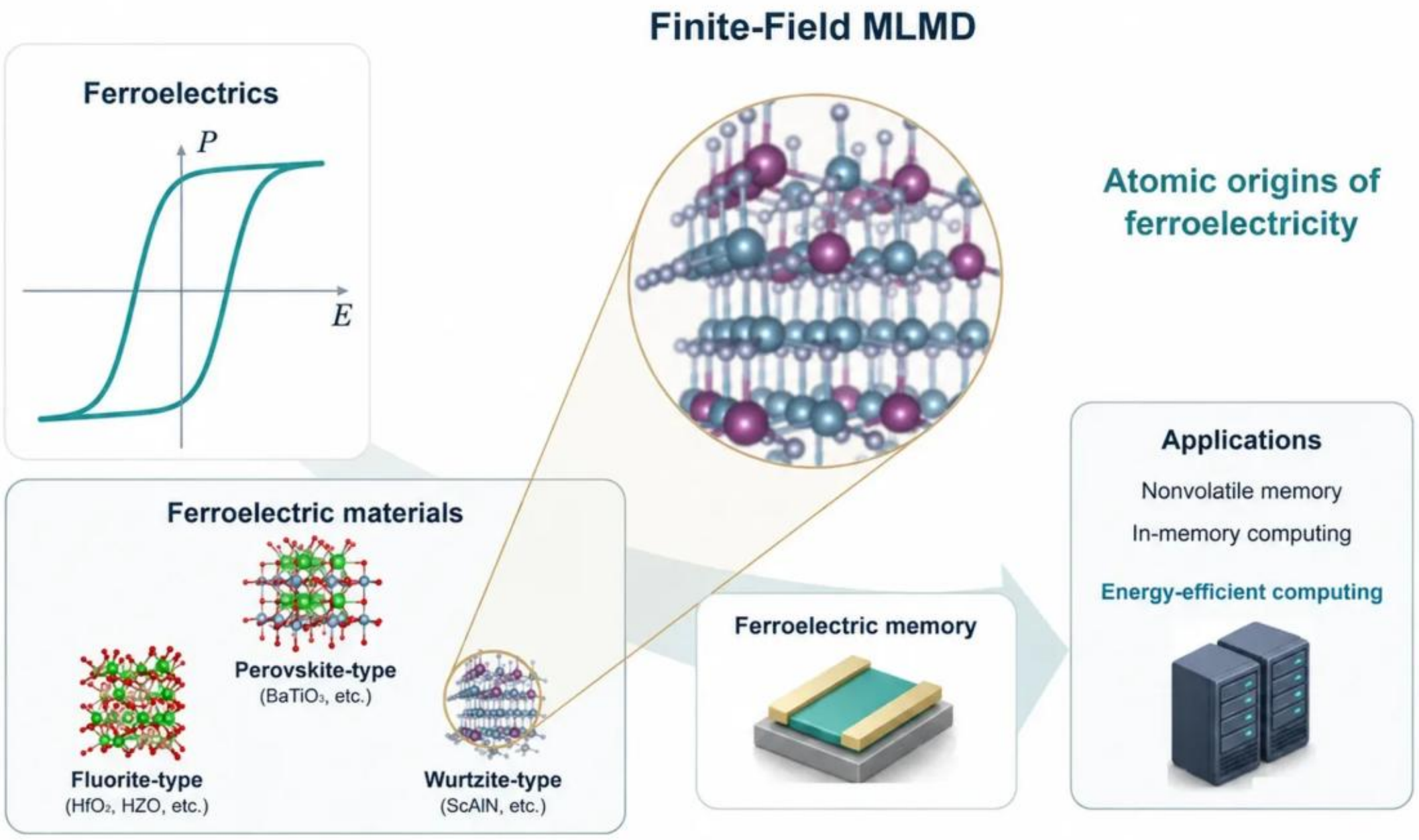

Fig. 1. Elucidating the atomic mechanisms of the ferroelectric response by FF-MLMD, and the extension to applications. The upper left shows a schematic of the hysteresis loop representing the relation between polarization ($P$) and electric field ($E$), and the lower left shows examples of perovskite-type, fluorite-type, and wurtzite-type structures. The center illustrates, using an enlarged portion of the wurtzite-type structure, a local atomic environment whose changes under an electric field are tracked. The insights gained by relating atomic motion to the macroscopic polarization response lead to lower power consumption in information processing through ferroelectric memories and in-memory computing.

A conceptual overview of this review is shown in Fig. 1. FF-MLMD relates the $P-E$ response of ferroelectrics with different crystal structures to the atomic motion proceeding under electric fields. This correspondence provides clues for understanding the atomic mechanisms of the ferroelectric response and for considering applications to ferroelectric memories and low-power information processing.

## 2. Overview of computational methods: finite-field machine-learning molecular dynamics

In FF-MLMD, atoms are moved using interatomic interactions and electric-field forces, and the polarization is evaluated from their trajectories. By recording the atomic configuration, applied electric field, and polarization on the same time axis, the $P - E$ hysteresis loop can be related to the atomic motion proceeding within it. This section describes the significance of examining the time evolution of atoms and outlines how such calculations are performed and how their results are interpreted.

## 2.1 Switching pathways and spatiotemporal evolution of polarization switching

The pathways and barriers obtained by the NEB method provide a basis for understanding the atomic movements that achieve switching.[28),29)] MD adds to this understanding of the pathway temporal information on how an ensemble of atoms at finite temperature responds to an electric field. Without specifying the switching pathway in advance, MD can track which atoms move first and how their surroundings respond under given temperature, electric-field, and boundary conditions.

Obtaining temporal information makes it possible to examine transient intermediate states and the order in which different atomic species respond. Furthermore, by computing the local polarization distribution at each time, one can distinguish whether switching occurs almost uniformly throughout the entire space or grows from certain regions. Such dynamic analyses have a substantial history, including studies of phase transitions and polarization rotation in BTO using the effective Hamiltonian method[60)–62)] and of domain nucleation and growth using shell models.[63)]

The advantage of using MLFFs lies in extending these analyses to large systems and long times and repeating them under different conditions. Enlarging the supercell allows regions with different polarization directions and their boundaries to be included in the same calculation. Extending the simulation time allows structural responses to be compared at different field-sweep rates. In a study of $HfO_2$ by Chen et al., a 340,000-step calculation was performed in approximately 14 GPU hours, whereas the computational cost of the corresponding AIMD was estimated at approximately 9 million CPU core hours.[64)] These figures are the actual cost and estimate for the computational environment of that study, and they exemplify the expansion of the range of conditions that can be computed.

## 2.2 Force calculation with machine-learning force fields and born effective charges

For interatomic forces, we use MLFFs trained on first-principles data for the target material or MLFFs obtained by fine-tuning universal models to the target material. To collect structure and force data, on-the-fly learning, in which the necessary first-principles calculations are added during MD, and active learning are also employed.[65),66)] VASP and other codes are used for first-principles calculations,[67),68)] and the local density approximation (LDA), PBEsol, $r^2$SCAN, and others are used as the reference functional.[69)–71)] In this review, we present the models and computational conditions needed to understand the results and refer the reader to the original papers for details of data generation and training.

The BEC represents the change in polarization with respect to atomic displacement, including the response of the electron distribution. In first-principles calculations, it can be evaluated using density-functional perturbation theory (DFPT).[21),48),72)] With the definition in which $\alpha$ denotes the polarization component and $\beta$ the direction of atomic displacement, the force acting on atom $\kappa$ at first order in the coupling to the electric field can be expressed as follows.

$$F_{\kappa\beta} = F_{\kappa\beta}^{\mathrm{MLFF}} + e \sum_{\alpha} Z_{\kappa,\alpha\beta}^{*} E_{\alpha}. \quad (1)$$

The first term in Eq. (1) is the interatomic force from the MLFF, and the second term is the electric-field force mediated by the BEC. $\kappa$ denotes the atom, $\alpha$ and $\beta$ denote Cartesian components, $e$ is the positive elementary charge, and $E_{\alpha}$ is the $\alpha$ component of the electric field. Here, $Z_{\kappa,\alpha\beta}^{*}$ is a component of the dimensionless BEC tensor normalized by the elementary charge, where $\alpha$ represents the direction of polarization and $\beta$ the direction of atomic displacement. When Equivar is used, the BEC is predicted from the atomic species and atomic configuration at each time step, and the atoms are moved by this total force.[50)]

In the model of Falletta et al. and in MACE-Field, forces, polarization, BECs, and other quantities are linked through the differential relations between energy and electrical response.[51),52)] In this case, the polarization is obtained as an output of the model. The theory of first-principles calculations under electric fields[73)] and the development of models that learn electrical response provide the basis for treating forces and polarization within the same framework. Learning methods that incorporate long-range interactions have also been developed,[74)–76)] and their influence on the electric-field response of BTO has been examined.[77)]

## 2.3 Evaluation of polarization and local

orientation based on atomic displacements

The polarization of a crystal is a quantity that connects the atomic configuration and the electronic state, and a theory for treating its changes has been established.[22,23] In the method based on BECs and atomic displacements presented in this review, a reference structure is defined for each material, and the polarization at each time is obtained from the following expression.

$$P_\alpha(t) = P_\alpha^{\mathrm{ref}} + \frac{e}{\Omega(t)} \sum_{\kappa,\beta} Z^*_{\kappa,\alpha\beta}(t) \Delta r_{\kappa\beta}(t). \quad (2)$$

In Eq. (2), $\Omega(t)$ is the cell volume at time $t$, and $\Delta r_{\kappa\beta}(t)$ is the displacement of atom $\kappa$ in the $\beta$ direction measured from the reference structure, which has the dimension of length. $P_\alpha^{\mathrm{ref}}$ is the polarization of the reference structure. When a nonpolar reference state is chosen as the polarization reference, we set $P_\alpha^{\mathrm{ref}} = 0$. This expression is given as the formula for evaluating polarization from displacements and the BECs of the instantaneous structure, as treated in this review. For BTO, $HfO_2$ and HZO, and ScAlN, the reference state and the atomic correspondence are defined for each structure.[64,78–81]

Movements across periodic boundaries are treated as continuous displacements. In calculations that allow cell deformation, the deformed lattice and cell volume are used. By storing each component of the polarization, switching along the field direction and polarization transiently arising in the transverse direction can be examined together.

Computing the polarization or relative displacements for local structural units allows the overall polarization change to be decomposed spatially. For example, in BTO, the local direction and amplitude are examined using the displacement of Ti relative to the center of the surrounding O octahedron as an indicator.[78,82] This makes it possible to distinguish cases in which the displacement decreases, the direction rotates, or regions with the opposite direction grow. By additionally considering displacements of each atomic species, bond lengths, and coordination numbers, the motions responsible for the polarization change can be identified more concretely.

## 2.4 Field sweeps and analysis of polarization and atomic trajectories

In the calculations, the target structure is first equilibrated at the prescribed temperature and mechanical conditions. Temperature and pressure are controlled using the Nosé–Hoover method, the Parrinello–Rahman method, or similar methods.[83–85] Fixing the cell shape allows the response at a given strain to be treated, whereas allowing deformation enables treatment of the coupling between lattice and atomic motion depending on the stress conditions. The condition with constant particle number, volume, and temperature is called NVT, and that with constant particle number, pressure, and temperature is called NPT. When the in-plane lattice is fixed to model thin films, the conditions are specified by distinguishing constrained directions from those allowed to relax. Strain in this review refers to the relative change in lattice length with respect to the reference lattice defined in each study, with positive values denoting tensile and negative values compressive strain. For in-plane biaxial strain, the same relative change is applied along the two in-plane directions. Computational platforms such as ASE, DeePMD-kit, and i-PI are used to implement the MD.[86–89]

To obtain hysteresis loops, the electric field is swept in the positive and negative directions. The field can be changed stepwise, with the polarization averaged at each step, or continuously, for example with a triangular waveform. The remanent polarization $P_{\mathrm{r}}$ is evaluated from the polarization when the field returns to zero, and the coercive field $E_{\mathrm{c}}$ from the field at which the polarization crosses zero on the switching branch. By comparing results under identical temperature, sweep rate, and mechanical conditions, the effect of each parameter on the response can be examined.

In trajectory analysis, times corresponding to characteristic regions of the $P - E$ curve are selected, and the atomic motion around those times is examined. Comparing the orientational distribution, the order of response of each atomic species, and coordination changes on the same time axis helps elucidate the mechanism. Comparing structures during switching with the NEB pathway makes it possible to relate the static energy landscape to dynamic processes. The next section turns to BTO, proceeding from the reproduction of phase transitions with large supercells to reorientation and the growth of switching nuclei under electric fields, and then introduces the stress-induced changes in hysteresis loops and the local motion responsible for the dielectric response.

# 3. Electric-field response and local atomic motion in perovskite-type $BaTiO_3$

The ferroelectricity of BTO is tied to local polar displacements and their spatial ordering. Studies using diffuse scattering, nuclear magnetic resonance (NMR), and total scattering have shown the importance of examining local displacements and their correlations in addition to the average structure.[90–92] Pictures linking lattice vibrations to the dielectric response have also been developed.[93,94] Examining how these local structures change under an electric field leads to an understanding of polarization switching and the dielectric response.

Among computational studies of BTO, Li et al. analyzed the migration pathway and barrier of 180° domain walls using the first-principles-based NEB method,[95] and Ludt et al. investigated temperature- and pressure-dependent phase transitions and the dynamic behavior of atoms by AIMD under NPT conditions.[30] There have also been studies of polarization rotation using effective Hamiltonians and of switching-nucleus formation using shell models.[61,63] Building on this foundation, FF-MLMD is an effort to track polarization and atomic motion simultaneously under an electric field and to extend such analyses to large systems.

Work in this direction includes the switching analysis of BTO under an electric field by Falletta et al.,[51] studies of supercell size, stress, and long-range interactions by Chen et al.,[77,78,96] and analyses of the electric-field response and dielectric properties by Sahashi et al.[81,82] In this section, we first discuss the reproduction of phase transitions with large supercells, and then examine, in turn, the reorientation during switching and its spatial progression. In doing so, we show what the extension of time and length scales enabled by MLFFs has added to our understanding of phase transitions and hysteresis loops.

## 3.1 Supercell-size dependence of phase-transition temperatures

The starting point for understanding the electric-field response of BTO is to capture, from atomic motion, which phase is stable at which temperature. With increasing temperature, BTO transforms from rhombohedral to orthorhombic, tetragonal, and cubic, with the polarization direction and lattice shape changing at each transition. Reproducing this sequence by MD requires treating the process in which local polar displacements become spatially correlated and their orientational order changes with temperature. The ability to compute the motion of large atomic ensembles in large supercells is therefore one of the merits of using MLFFs.

Chen et al. used a PBEsol-based MACE model to investigate the phase-transition sequence of BTO from the angles of the projected Ti displacement vectors and the temperature dependence of the lattice constants.[97] Figure 2(a) shows the temperature derivatives of the angles of the Ti displacement vectors projected onto the $ab$, $bc$, and $ac$ planes. By matching the temperature ranges in which the angular changes become large with the splitting and degeneracy of the lattice constants in Fig. 2(b), they identified the transitions from rhombohedral to orthorhombic, tetragonal, and cubic. Tracking the angular changes of local displacements together with the lattice shape makes it possible to evaluate the transition temperatures in connection with atomic motion.

Figure 2(c) compares the three transition temperatures for supercell sizes from 5×5×5 to 10×10×10. The transition temperatures change as the supercell size increases, and the change becomes gradual above 8×8×8, although a residual size dependence remains.[97] An 8×8×8 supercell corresponds to 2560 atoms. Enabling such comparisons is a concrete advantage of large-scale MD. The dashed lines in the figure indicate experimental values, allowing the size dependence within the calculations to be evaluated separately from the deviation from experiment.

Examining the supercell-size dependence and reproducing the experimental transition temperatures must be evaluated separately. Sahashi et al. compared models based on LDA, PBEsol, and $r^2$SCAN and showed that, for the three transitions examined, the $r^2$SCAN-based model reduces the deviation from experiment.[82] Figure 2(d) shows the $r^2$SCAN results. The mean absolute errors (MAEs), evaluated from the mean transition temperatures over the supercell-size series in that study, were 173.1, 87.9, and 41.1 K for LDA, PBEsol, and $r^2$SCAN, respectively, and the $r^2$SCAN-based model was selected for the analysis of the finite-temperature dielectric response. The ability to handle large supercells allows the size dependence to be compared, and, on the basis of this comparison, differences in phase stability originating from the electronic-structure calculations can also be examined. In Sect. 3.5, this model is used to relate local atomic motion

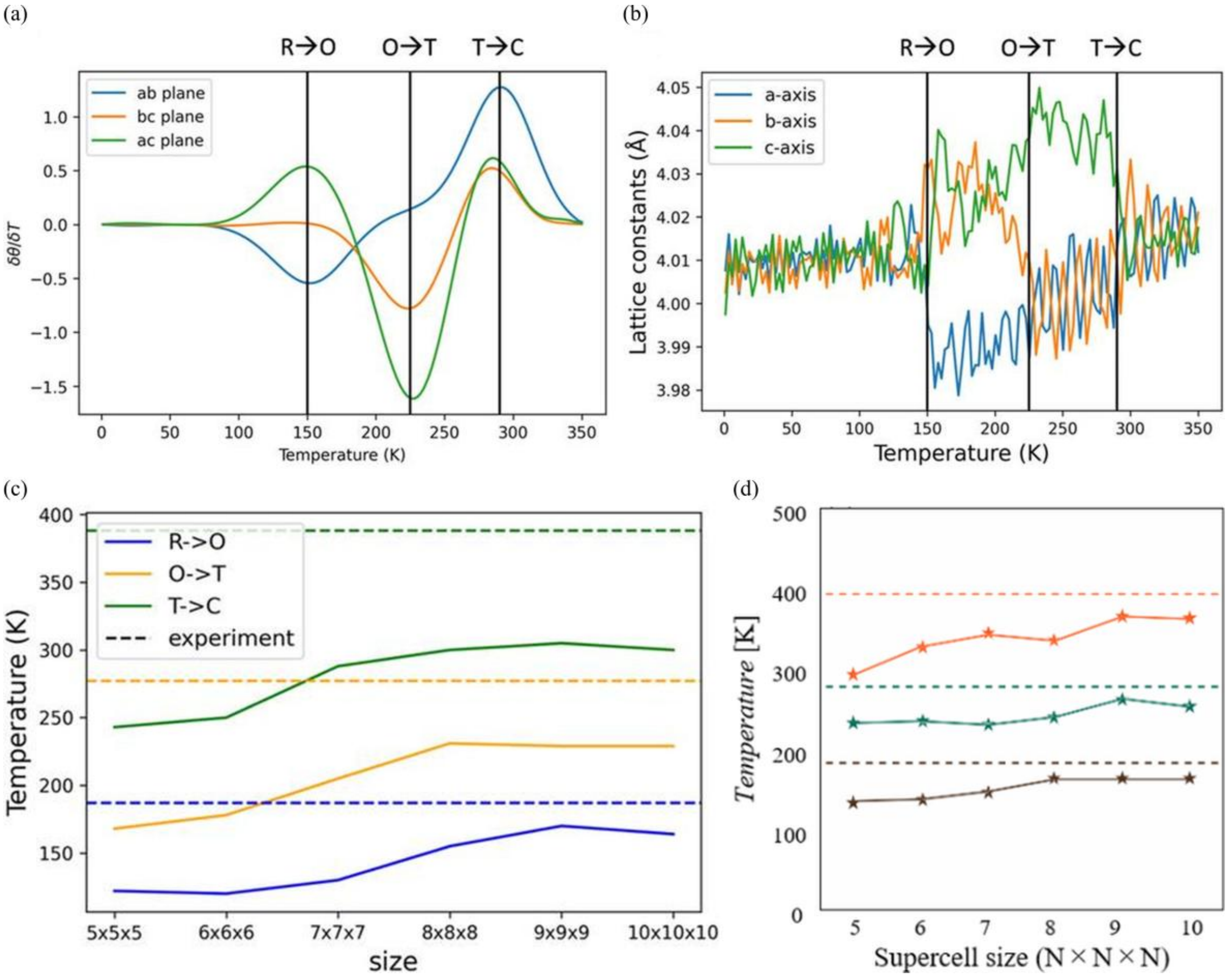

Fig. 2. Identification of phase transitions in BTO and supercell-size dependence of the transition temperatures obtained with PBEsol- and $r^2$SCAN-based MLFFs. (a) Temperature derivatives of the angles of the Ti displacement vectors projected onto the $ab$, $bc$, and $ac$ planes, and (b) temperature dependence of the lattice constants along the $a$, $b$, and $c$ axes. The vertical lines in (a) and (b) indicate the R→O, O→T, and T→C transitions, where R, O, T, and C denote the rhombohedral, orthorhombic, tetragonal, and cubic phases, respectively. (c) Transition temperatures obtained with 5×5×5 to 10×10×10 supercells. (d) Supercell-size dependence of the transition temperatures obtained with the $r^2$SCAN-based model. In (c) and (d), solid lines indicate calculated values and dashed lines indicate experimental values. (a)–(c) Adapted from Ref.[97] ; (d) adapted from Ref.[82] .

to the dielectric response.

The ability of MLFFs to perform finite-temperature calculations on large supercells not only increases the number of atoms that can be computed but also enables the phase and orientational order prior to field application to be captured stably. This provides the foundation for analyzing the electric-field response at a specific phase and temperature. Next, on this foundation, we apply an electric field and consider what atomic motion appears during polarization switching.

## 3.2 Two-step polarization switching accompanied by transverse polarization

When the polarization along the field direction changes from positive to negative, which pathway do the local polar displacements follow? In BTO, 180° switching via two 90° switching events has been observed experimentally.[26] Understanding this process requires tracking not only the polarization along the field direction but also the transverse polarization and local displacements as switching proceeds.

Chen et al. used PBEsol-based MACE and Equivar to analyze the electric-field response of tetragonal BTO under NPT conditions at 250 K.[96] Figure 3 shows the polarization components along the $a$, $b$, and $c$ axes as functions of the applied electric field. In the region where the $c$-axis component changes sign, the $a$- or $b$-axis component, which is normally small, temporarily becomes large. A transverse response was thus contained within a change that appears as a single switching event when only the polarization along the field direction is considered.

By relating the emergence of this transverse component to the analysis of local displacements, Chen et al. interpreted the process as proceeding via two successive 90° switching steps.[96] What Fig. 3 shows is the field dependence of the three polarization components; the local switching pathway is examined together with an analysis of the atomic configurations. The fact that the macroscopic loop and the atomic motion can be obtained from the same calculation is what makes this correspondence possible.

These analyses showed not only the pathway connecting the structures before and after switching, but also that intermediate states appear under an electric field at finite temperature and how they contribute to the time evolution of the polarization. By relating the hysteresis loop along the field direction to the atomic trajectories, a change that appears as a single switching event can be understood as a stepwise reorientation. The next question is whether this reorientation occurs almost simultaneously throughout the entire space or spreads from certain regions.

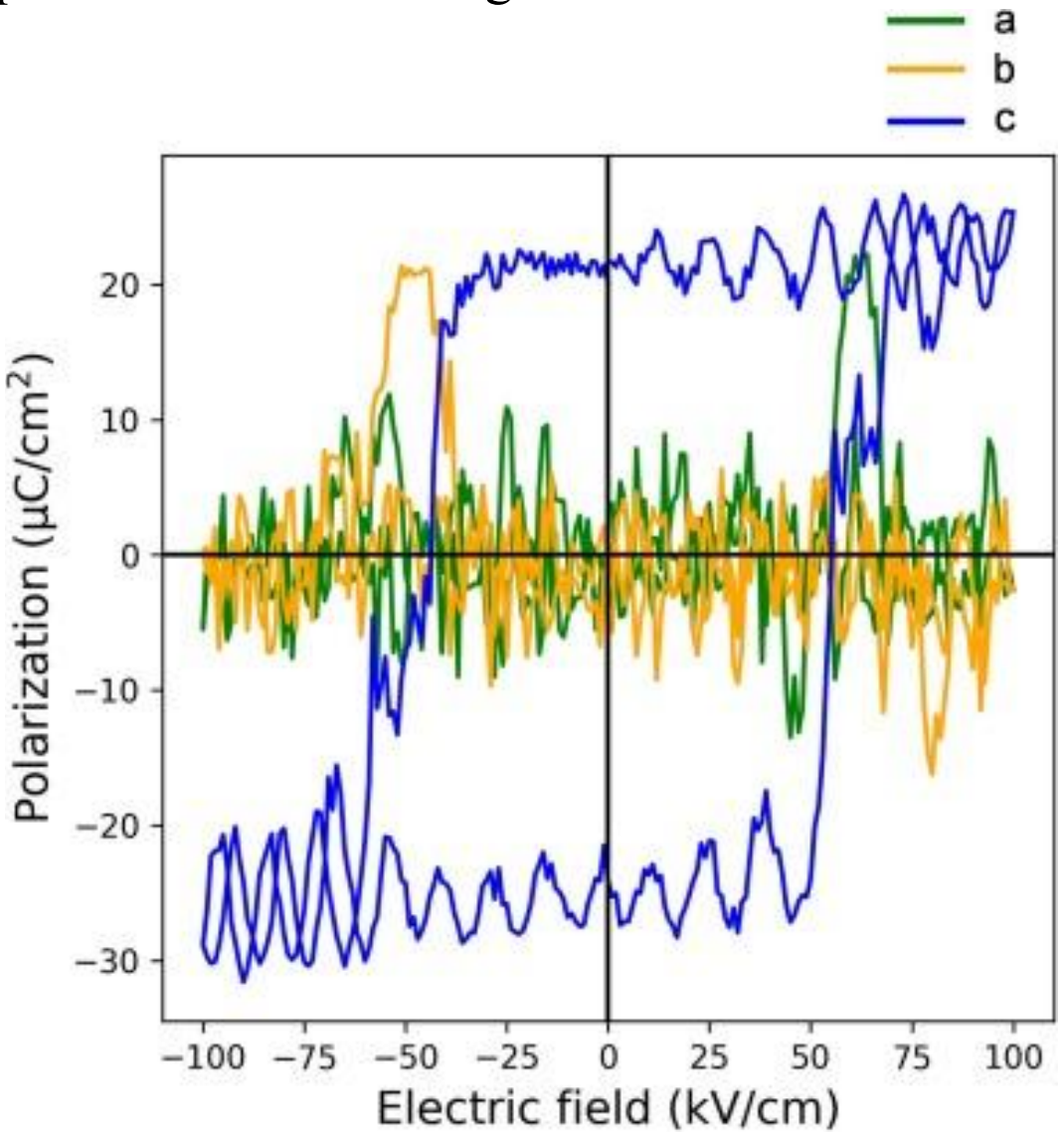

Fig. 3. Emergence of transverse polarization during polarization switching in BTO. Electric-field dependence of the polarization components along the $a$, $b$, and $c$ axes at 250 K. The green, orange, and blue curves indicate the $a$, $b$, and $c$ components, respectively. Near the reversal of the $c$ component, the polarization along the $a$ or $b$ direction temporarily increases. Adapted from Ref.[96]. A PBEsol-based model was used for the calculations.

## 3.3 Supercell-size-dependent switching-nucleus formation and domain growth

The advantage of extending the supercell size is not limited to zero-field phase transitions. When examining how the local reorientation discussed in the previous subsection proceeds throughout space, a computational domain large enough to contain switching nuclei and their growth becomes important. By relating the $P-E$ curve to the distribution of local polarization, the size dependence of the hysteresis loop can be understood as a change in the switching mechanism.

In polarization switching, it is important to include regions of different orientations and their boundaries within the same calculation. Chen et al. used a PBEsol-based model to compare switching for different supercell sizes under NPT conditions at 250 K.[78] In addition to supercells elongated in one direction, they also examined supercells expanded equally in all directions, investigating the effects of size and shape.

Figure 4(a) shows the $P-E$ curves of 8×8×8, 8×8×16, 8×8×24, and 8×8×32 supercells, in which the supercell length along one direction is varied, demonstrating that the switching field changes with the shape and length of the supercell. The local polarization distributions in Fig. 4(b) allow one to follow the process in which oppositely oriented regions appear, spread as the MD steps proceed, and eventually switch the entire system. Separately, Fig. 4(c) shows the coercive fields obtained for a series of isotropic supercells. Expanding from 8×8×8 to 10×10×10 increases the coercive field from approximately 60 kV/cm to approximately 100 kV/cm, after which the change becomes small.[78] Distinguishing the shape-varied comparison from the isotropic size comparison makes it possible to examine the effect of the computational domain on switching.

These results show that extending the computational domain changes the very switching mechanism that can be represented. Handling large supercells with MLFFs has made it possible to investigate the process in which switching nuclei arise from local fluctuations and the overall polarization changes via domain walls. The rotation of local displacements and domain growth can also be analyzed together, so that the local pathway and the spatial progression of switching can be examined separately. Next, we consider how this process is altered by external stress.

## 3.4 Hysteresis loops and local polarization orientation under stress

In BTO, the polarization direction and lattice deformation are coupled. The relationship between strain and electromechanical response has been studied using first-principles-based models and experiments.[98,99] FF-MLMD provides a means of linking stress-induced changes in the $P-E$ curve to the atomic configurations during switching.

Chen et al. used PBEsol-based MACE and Equivar to analyze tetragonal BTO at 250 K under uniaxial compressive stress along the initial polarization direction.[96] In the stress-induced structural response, a conversion in which the polarization rotates by approximately 90° from its initial direction appeared upon compression exceeding approximately 120 MPa. This change appeared in both the local displacements and the lattice constants.

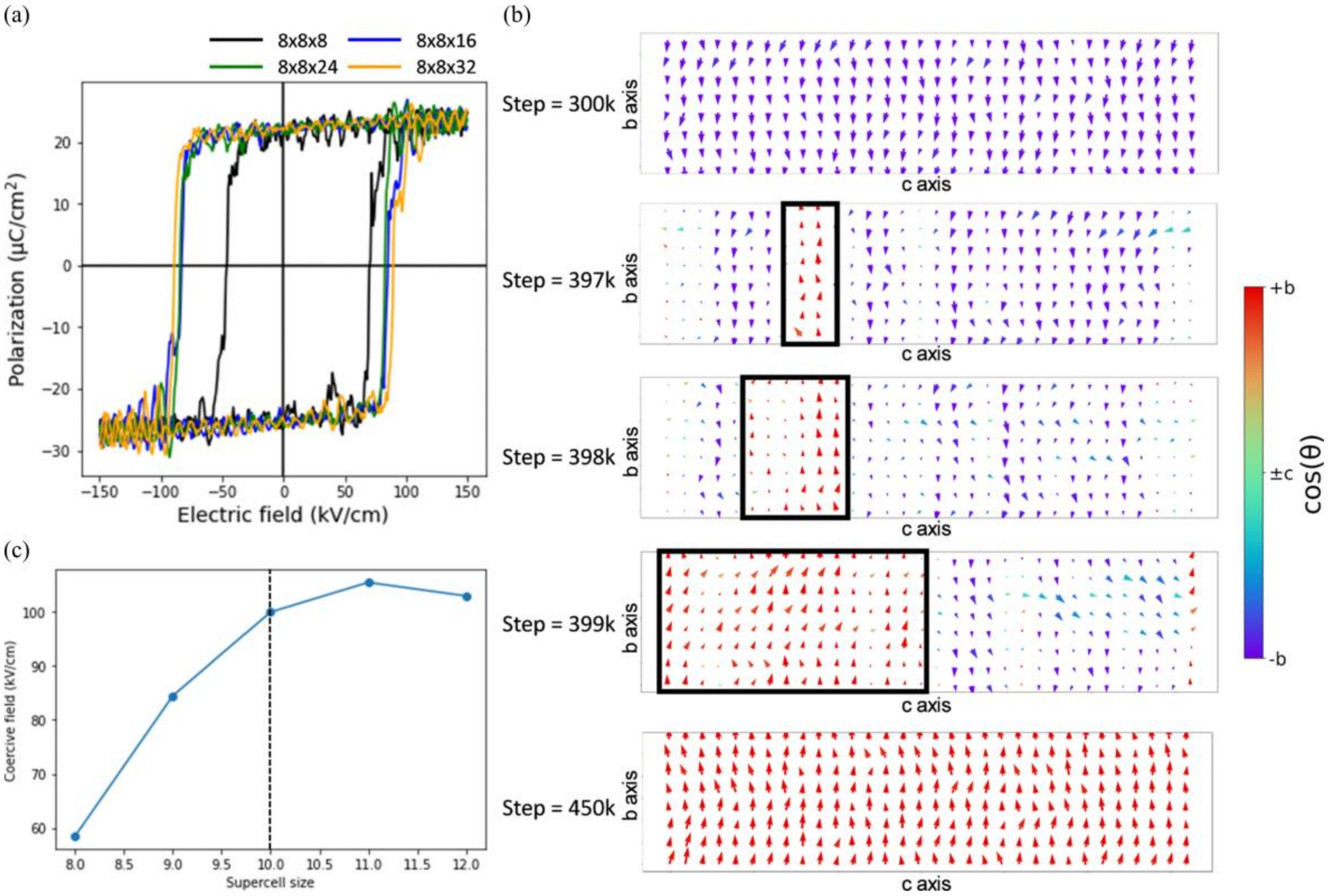

Fig. 4. Effects of supercell size and shape on the hysteresis loop and polarization switching process in BTO. (a) $P - E$ hysteresis loops of 8×8×8, 8×8×16, 8×8×24, and 8×8×32 supercells. (b) Local polarization distributions in the $b - c$ cross section during switching. From top to bottom, the configurations at MD steps 300000, 397000, 398000, 399000, and 450000 are shown. The black frames indicate the growth of the switched region, and red and purple correspond to orientations along the $+b$ and $-b$ directions, respectively. (c) Size dependence of the coercive field in isotropic $n \times n \times n$ supercells. The horizontal axis represents the number of repetitions $n$. Adapted from Ref.[78] . A PBEsol-based model was used for the calculations.

In Fig. 5, the open loop at zero stress changes into a double hysteresis loop at 80 MPa, and at 160 MPa the polarization change within the displayed field range becomes small. The decrease in remanent polarization and coercive field with increasing stress manifests as a change in the loop shape.[96] By examining the polarization along each axis and the local orientation, the changes in the loop could be related to the orientational states selected under stress.

In this analysis, the electric field and stress are controlled independently, and the polarization and atomic configurations are tracked simultaneously. This makes it possible to trace the stress-induced change in properties down to changes in the structures selected during switching. Combined with the supercell-size results, this shows that both the mechanical conditions that select the local orientation and the space required for the switched regions to grow are important. So far, we have dealt with reorientation driven by large electric fields. Next, we focus on how much the orientational distribution changes under small electric fields and consider the large dielectric response.

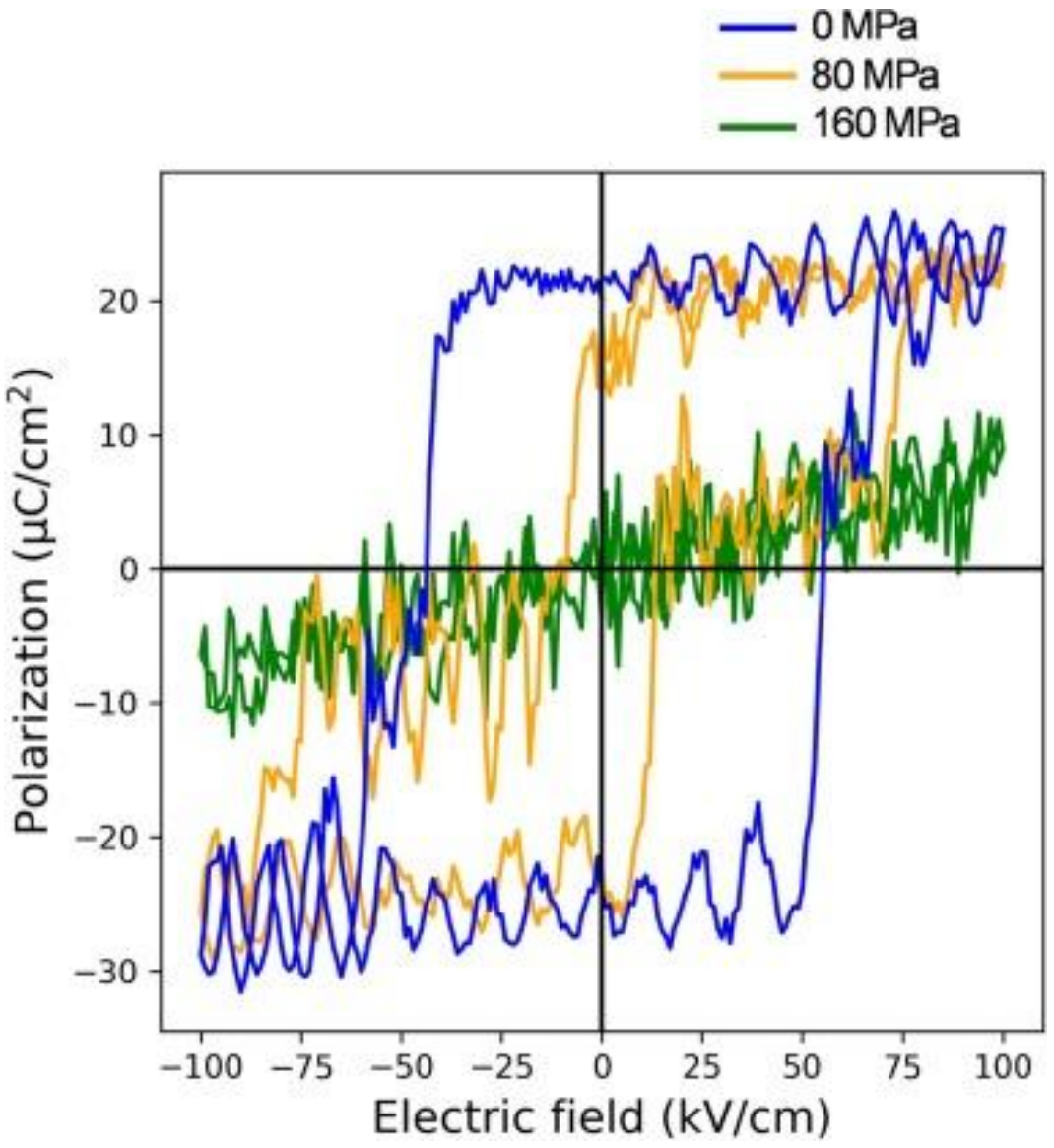

Fig. 5. Changes in the $P - E$ hysteresis loop of BTO due to uniaxial compressive stress. $P - E$ curves at 250 K with compressive stresses of 0, 80, and 160 MPa applied along the initial polarization direction. The blue, orange, and green curves correspond to the respective stress conditions. A double hysteresis loop appears at 80 MPa, and at 160 MPa the polarization change within the displayed field range becomes small. Adapted from Ref.[96]. A PBEsol-based model was used for the calculations.

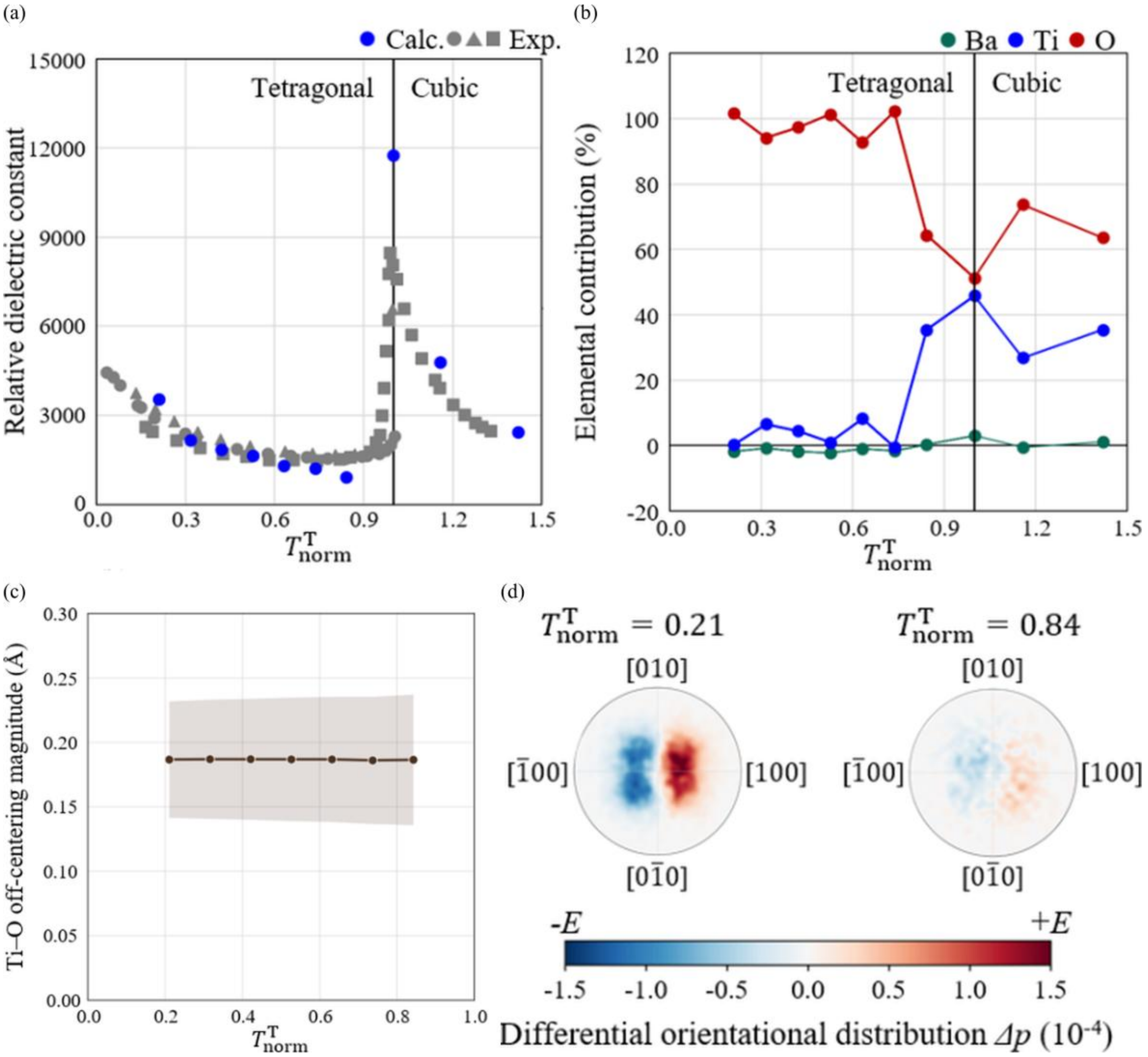

Fig. 6. Temperature dependence of the dielectric response of BTO and electric-field response of local Ti–O off-centering. (a) Normalized-temperature dependence of the relative dielectric constant. Blue circles indicate calculated values, and gray symbols indicate experimental values. (b) Contributions of Ba, Ti, and O to the polarization response. (c) Magnitude of local Ti–O off-centering. Points indicate mean values, and bands indicate standard deviations. (d) Difference in the orientational probability distributions under positive and negative electric fields at normalized temperatures of 0.21 and 0.84. The [001] direction is taken as the polar axis; the radial direction represents the polar angle and the circumferential direction represents the azimuthal angle. Normalized temperatures of 0 and 1 correspond to the O–T and T–C transitions, respectively. Results obtained with an $r^2$SCAN-based MLFF. Adapted from Ref.[82].

### 3.5 Electric-field response of local orientation and temperature and strain dependence of the dielectric constant

The existence of local polar displacements and a strong response of that structure to an electric field are distinct properties. To investigate the origin of the dielectric response, it is necessary to examine not only the amplitude of the local displacements but also how their orientational distribution changes with the electric field. Building on a study that treated the thermodynamic and dielectric response of BTO with a machine-learning model[100] and a study that related structure to the direction-dependent electric-field response,[81] Sahashi et al. analyzed the response of local displacements.[82]

For the finite-temperature analysis, an $r^2$SCAN-based model was used to examine a temperature series of 260–320 K within the tetragonal phase and a series at 290 K with varying in-plane biaxial strain. This model differs from the PBEsol-based model of Chen et al. used in the preceding subsections (Fig. 2). The horizontal axis of Fig. 6(a) is the normalized temperature $T_{norm}^{T}$, in which the O–T and T–C transitions are set to 0 and 1, respectively, allowing the calculated and experimental temperature dependences to be compared. Viewed together with Fig. 6(c), over the analyzed tetragonal temperature series the transverse dielectric constant decreased by approximately 74%, whereas the change in the mean magnitude of the local Ti–O off-centering remained within 0.2%. Even though the length of the local displacements was nearly preserved, the response to the electric field changed substantially.

As shown in Fig. 6(d), this difference was captured by comparing the orientational distributions under positive and negative electric fields. On the low-temperature side, the directions whose occupancy increases and decreases depending on the sign of the field were clearly separated, whereas on the high-temperature side the change in the distribution became small. The change in the dielectric constant corresponded not to the amplitude but to the extent to which the orientational distribution changes with the electric field.

In the strain series as well, changing the in-plane strain from −0.3% to +0.3% increased the transverse dielectric constant by a factor of approximately 6.6, and the relative dielectric constant was higher under conditions in which the electric-field response of the local orientation was larger. Changes produced by the distinct operations of temperature and strain could thus be organized in terms of a common structural quantity, the local orientational response. Figures 7(a) and 7(b) show the strain dependence of the relative dielectric constant and the orientational distribution.

To quantify the electric-field response of the local orientation, Sahashi et al. used, for each Ti atom $i$, the local displacement $\mathbf{u}_i$ pointing from the center of the cage formed by the six nearest-neighbor O atoms toward the Ti atom.[82]

$$\mathbf{u}_i = \mathbf{r}_{\mathrm{Ti},i} - \frac{1}{6}\sum_{j=1}^{6} \mathbf{r}_{\mathrm{O},ij}. \tag{3}$$

Here, $\mathbf{r}_{\mathrm{Ti},i}$ is the position of Ti atom $i$, and $\mathbf{r}_{\mathrm{O},ij}$ is the position of its nearest-neighbor O atom $j$. The O atoms forming the cage are treated so that they form a continuous arrangement around the Ti atom, even when they straddle the periodic boundaries. The $x$, $y$, and $z$ axes are taken along the crystallographic $a$, $b$, and $c$ axes, respectively. The direction of the local displacement is expressed by the polar angle $\theta_i$ measured from the $c$ axis, that is, the [001] direction, and the azimuthal angle $\phi_i$ about that axis.

$$\theta_i = \cos^{-1}\left(\frac{u_{i,z}}{|\mathbf{u}_i|}\right). \tag{4}$$

The azimuthal angle $\phi_i$ is defined to be 0 when the projection of the local displacement onto the $ab$ plane points in the positive direction of the $a$ axis. The mean polar angle alone cannot adequately distinguish reorientation toward the positive and negative directions of the $a$ axis. Therefore, the unit vector of the local displacement was projected onto the $a$ axis, and its average under an electric field $E$ was defined by the following equation.

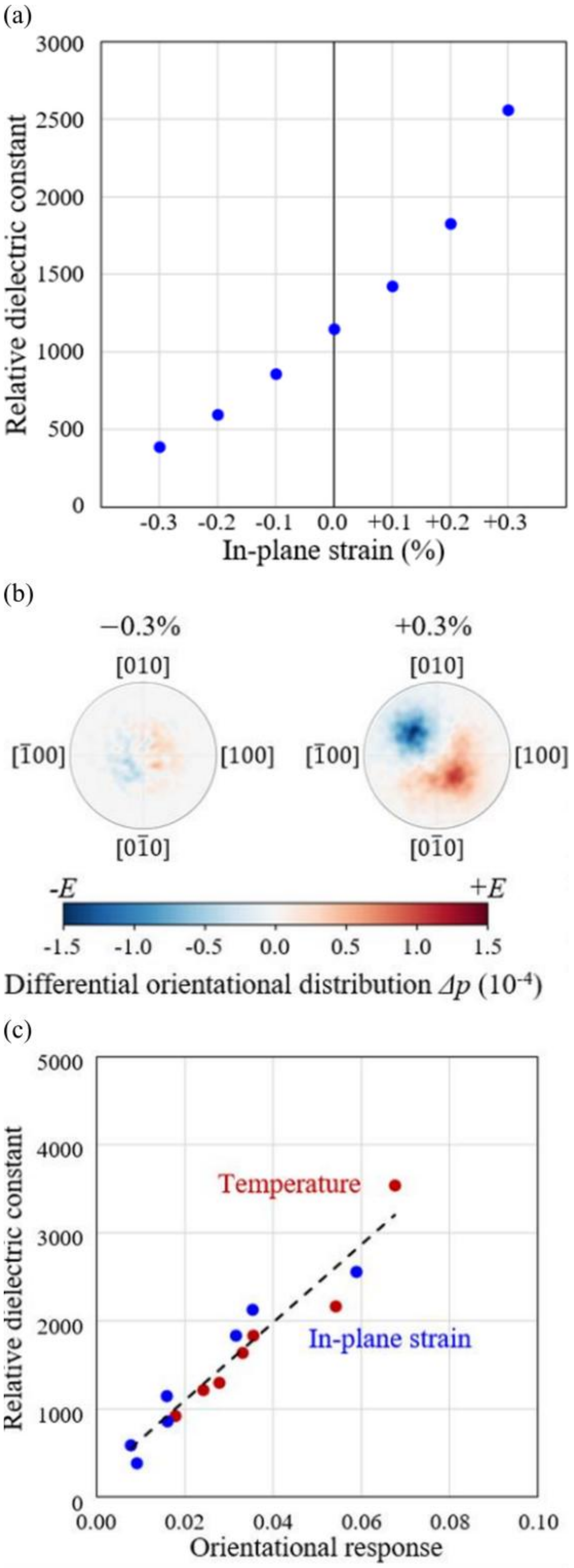

Fig. 7. Strain control of the dielectric response and local orientational response in BTO. (a) In-plane biaxial strain dependence of the relative dielectric constant at 290 K. (b) Difference in the orientational probability distributions of local Ti–O off-centering under positive and negative electric fields, obtained under in-plane biaxial strains of −0.3% and +0.3%. (c) Relationship between the orientational response $R_x$ and the relative dielectric constant for the temperature and in-plane strain series. The dashed line indicates a linear regression over both series. Positive and negative strains correspond to tensile and compressive strains, respectively. Results obtained with an $r^2$SCAN-based MLFF. Adapted from Ref.[82].

$$C_x(E) = \left\langle \frac{u_{i,x}}{|\mathbf{u}_i|} \right\rangle_E = \langle \sin\theta_i \cos\phi_i \rangle_E. \quad (5)$$

$\langle \cdot \rangle_E$ denotes the average over the local Ti–O off-centering contained in the structures corresponding to the electric field $E$. From the values obtained under electric fields $+E$ and $-E$ of equal magnitude and opposite direction, $R_x$, which represents the electric-field response of the orientational distribution, is obtained.

$$R_x = \frac{C_x(+E) - C_x(-E)}{2}. \quad (6)$$

When the dielectric constants of the temperature and strain series are organized against this $R_x$ in Fig. 7(c), both series follow a common linear relationship, and the coefficient of determination of the linear regression over the combined series was $R^2 = 0.925$.[82] Because $R_x$ is computed from the displacements normalized to unit vectors, it does not directly include the amplitude of the local displacements or BEC weighting. The fact that the dielectric response could be organized by an independently evaluated orientational response indicates that the ease with which the orientational distribution changes governs the response. An analysis resolved by atomic species showed that the O displacements make a large contribution on the low-temperature side of the tetragonal phase. Using the relative Ti–O displacement allows the motion of Ti and the surrounding O atoms to be captured as a change in the orientational distribution. The contributions of the individual atomic species are shown in Fig. 6(b).

To evaluate the electric-field responsiveness of the local orientation, it is important to examine how much the orientational distribution changes under positive and negative electric fields. By evaluating, in addition to the magnitude of the local displacements, how much the orientational distribution changes in response to the electric field, changes in the dielectric constant with temperature and strain can be interpreted from atomic trajectories.

Obtaining this insight required examining not only the average structure as a function of temperature and strain but also the change in the distribution when an electric field is applied under each condition. Relating structure to response through FF-MLMD made it possible to identify the degrees of freedom responsible for the change in the dielectric constant. The ability to repeat calculations in which conditions are varied independently is another advantage of using MLFFs.

In BTO, switching and the dielectric response could be understood by tracking the direction of local displacements relative to the Ti–O octahedra and their spatial orientational order. In fluorite-type $HfO_2$-based systems, oxygen atoms with different local coordinations participate in switching, and the rearrangement of bonds and coordination becomes important. In the next section, we address the electric-field response of $HfO_2$ and HZO and investigate the hysteresis loops and lattice response, as well as the oxygen motion underlying them.

## 4. Electric-field response and cooperative oxygen rearrangement in fluorite-type $HfO_2$-based ferroelectrics

The discovery of ferroelectricity in $HfO_2$-based thin films prompted research on fluorite-type oxides as materials whose polarization can be controlled by an electric field.[13–15] Searches for polar phases by first-principles calculations[101] and structural analyses by electron microscopy[102] have advanced the understanding of the polar orthorhombic $Pca2_1$ phase. The next important question is how, within this structure, oxygen moves under an electric field and thereby changes the polarization.

In AIMD of $HfO_2$, polarization switching under an electric field has been analyzed in terms of atomic motion.[31] Wu et al. also described multiple phases of $HfO_2$ with Deep Potential and established a basis for treating temperature-induced phase transitions with large-scale MD.[103] In fluorite-type $HfO_2$-based ferroelectrics, strain-induced changes in the piezoelectric response have also been reported;[104] thus, understanding the electric-field response requires tracking not only the polarization but also lattice deformation and oxygen coordination. Below, starting from the hysteresis and strain response of $HfO_2$, we discuss the oxygen coordination exchange that occurs during switching in HZO and the effect of the associated local deformation on the macroscopic lattice response.

Analyses of $HfO_2$ by FF-MLMD extend from local oxygen motion to domain switching. Ma et al. showed the relationship between field-driven continuous structural changes and oxygen-ion transport.[57] Zhu et al. analyzed $HfO_2$ containing interstitial dopants and linked the promotion of switching to the formation of mobile domain walls.[58] Yang et al. connected deep-learning-based atomistic calculations to multiscale analysis and examined how the formation of switching nuclei and domain-wall motion affect the coercive field.[59] Against this broad background, this section introduces the insights into strain response, oxygen coordination exchange, and local deformation obtained by Chen et al. and Sahashi et al., who related hysteresis loops to atomic trajectories.

## 4.1 Strain dependence of polarization and dielectric constant in $HfO_2$

Chen et al. combined MACE fine-tuned on PBEsol data with BEC prediction by Equivar to analyze the electric-field response of $Pca2_1$-phase $HfO_2$.[64] Sweeping the field in the positive and negative directions yielded a $P-E$ hysteresis loop with a remanent polarization of approximately 48 $\mu C/cm^2$. This remanent polarization is comparable to the 54 $\mu C/cm^2$ reported by Fan et al. using AIMD, demonstrating that polarization switching in $HfO_2$ is also captured by FF-MLMD.[31,64]

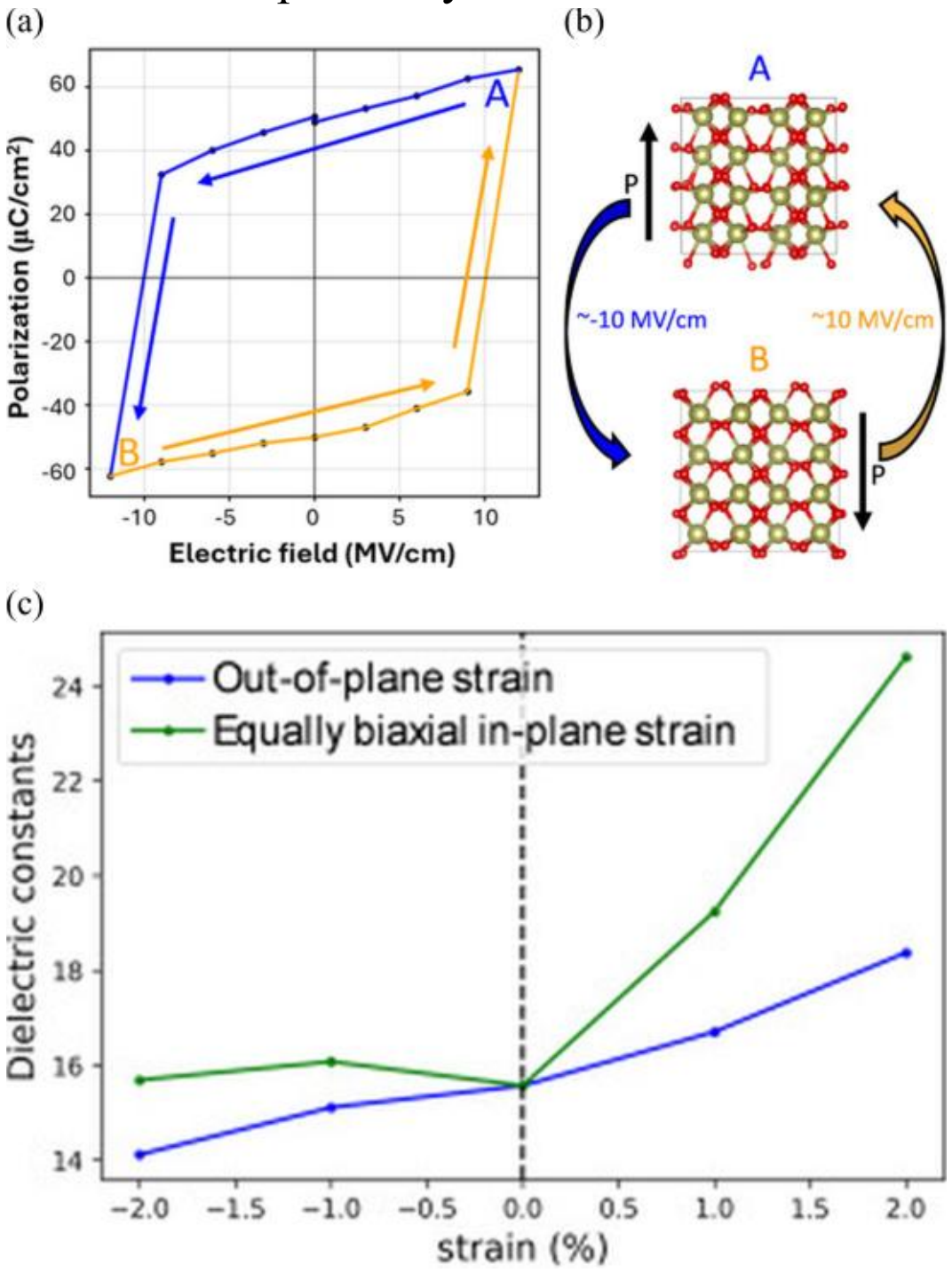

Fig. 8. Polarization switching and strain dependence of the dielectric constant in $HfO_2$. (a) $P-E$ hysteresis loop of the polar orthorhombic $Pca2_1$ phase. Arrows indicate the field-sweep direction. (b) Polar structures with opposite polarization directions corresponding to A and B in (a), and a schematic of switching. (c) Dielectric constant as a function of out-of-plane strain (blue) and equibiaxial in-plane strain (green). Positive and negative strains denote tensile and compressive strain, respectively. Adapted from Ref.[64].

Figure 8(b) shows the structures corresponding to states A and B on the loop in Fig. 8(a). These are polar states with opposite polarization directions, confirming the relationship between the loop and the atomic configurations. Chen et al. further varied the strain and analyzed the magnitude of the polarization and the response to small electric fields.[64] Whereas the original work reports a decrease in polarization under in-plane tensile strain, Fig. 8(c) shows that the dielectric constant increases on the same tensile side. The degree of this increase also differs between in-plane biaxial strain and out-of-plane strain. Evaluating the magnitude of the polarization separately from its susceptibility to the electric field makes the effect of strain concrete.

Under in-plane tensile strain, a decrease in polarization and an increase in dielectric response appear simultaneously. A large polarization and a polarization that is easily changed by an electric field are distinct properties. Comparing the responses under electric fields allowed these two to be evaluated separately. The significance of this analysis lies in enabling strain-induced property changes to be understood separately in terms of the polarization magnitude within the polar phase and the slope of its response.

## 4.2 Polarization switching pathway in HZO involving oxygen coordination exchange

The polar orthorhombic phase of fluorite-type $HfO_2$-based ferroelectrics contains oxygen with three neighboring cations (3-coordinated oxygen, O3c) and oxygen with four (4-coordinated oxygen, O4c). For polarization switching, in addition to pathways in which oxygen moves while retaining its coordination, pathways in which the roles of 3- and 4-coordinated oxygen are interchanged are also conceivable. Mu et al. used the climbing-image NEB (CI-NEB) method, which locates the saddle point of a pathway, to propose switching pathways involving this coordination exchange as candidates.[105] To clarify which pathway is actually followed when an electric field is applied at finite temperature, the oxygen atoms must be tracked as the same atoms throughout switching.

Among these materials, Sahashi et al. focused on HZO, which contains equal amounts of Hf and Zr, and analyzed its switching process by FF-MLMD.[79] Using MACE-Field fine-tuned on PBEsol data, they examined a 2592-atom supercell with disordered Hf/Zr configurations at 400 K. The $P-E$ hysteresis loop shown in Fig. 9(a) has a remanent polarization of approximately 48.3 $\mu C/cm^2$ and a coercive field of 7.59 MV/cm; the analyses below correspond to the switching segments of this loop. Figure 9(b) schematically shows the local configurations of 3- and 4-coordinated oxygen in HZO.

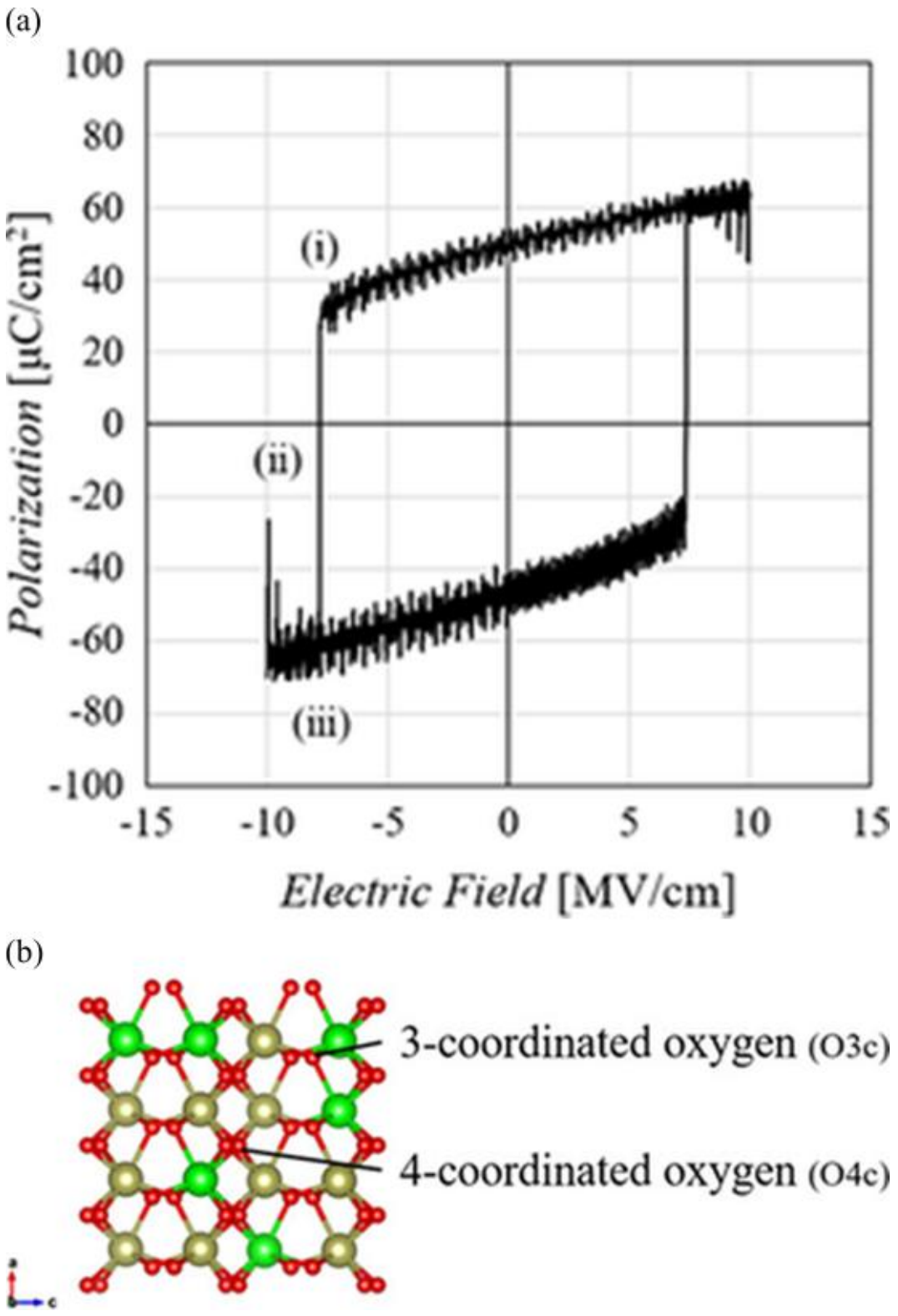

Fig. 9. $P-E$ hysteresis loop and local oxygen coordination in HZO. (a) $P-E$ hysteresis loop obtained from FF-MLMD of a 2592-atom supercell at 400 K. (b) Schematic of the configurations of 3-coordinated oxygen O3c and 4-coordinated oxygen O4c in the polar structure of HZO. O3c and O4c denote oxygen atoms with three and four neighboring Hf or Zr cations, respectively. Adapted from Ref.[79].

Tracking the oxygen trajectories revealed that, during switching, O3c→O4c and O4c→O3c exchanges proceeded within the same interval. Rather than crossing a cation plane, the oxygen moved inside the cage formed by the surrounding cations and exchanged its coordination number by changing its bonding partners. FF-MLMD, which does not prescribe the switching pathway in advance, thus identified the switching realized under these conditions as a cooperative coordination exchange between two oxygen populations.[79]

Furthermore, comparing the MD trajectories with the CI-NEB pathway in Figs. 10(a) and 10(b) shows that oxygen undergoing the O3c→O4c exchange temporarily detours sideways. The cation–oxygen distances in Figs. 10(c) and 10(d) reveal that it moved while keeping the newly forming fourth cation–oxygen bond short. In contrast, the detour was small for the reverse O4c→O3c exchange. Although the two exchanges proceed cooperatively, the actual motions are not mirror images of each other.[79]

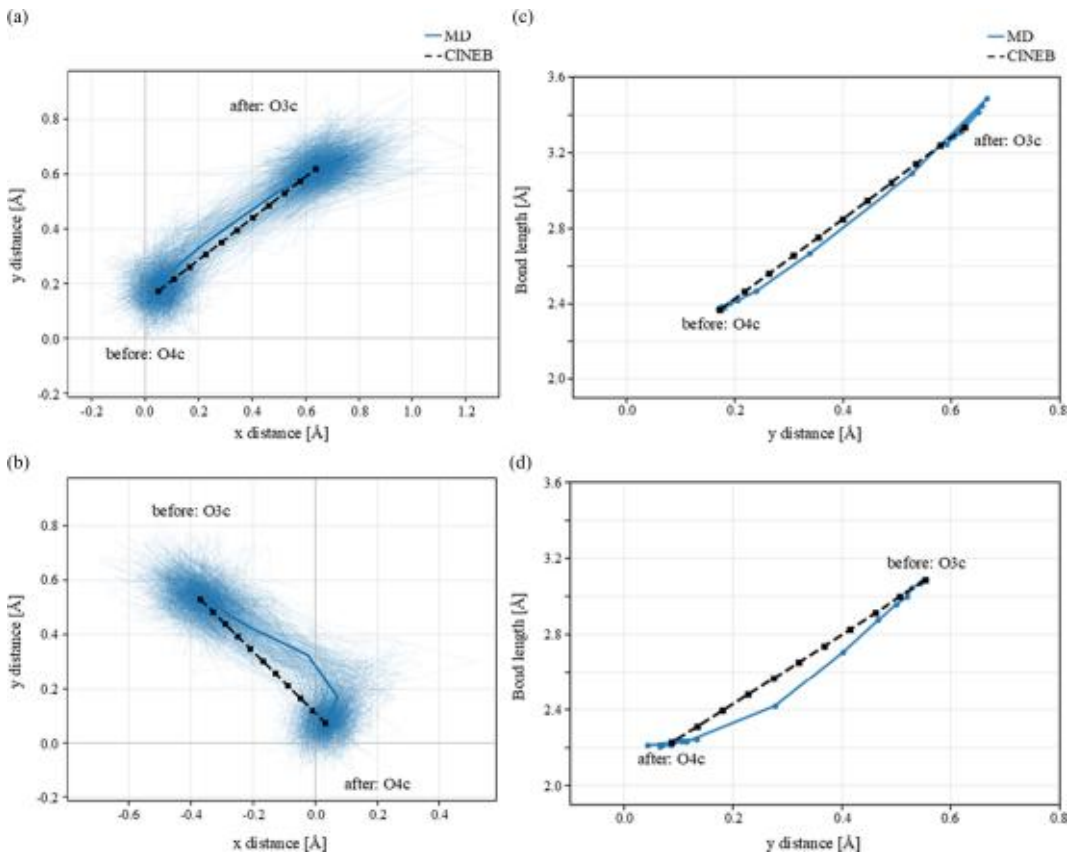

Fig. 10. Comparison of dynamic trajectories and static switching pathways for oxygen coordination exchange in HZO. $x-y$ projections of oxygen trajectories inside the cation cage for (a) O4c→O3c and (b) O3c→O4c exchanges. Thin blue lines show MD trajectories of individual oxygen atoms, thick blue lines show the average path, and black dashed lines show the CI-NEB pathway. (c), (d) Cation–oxygen distances involved in bond breaking and formation for the exchanges in (a) and (b), respectively, plotted against the oxygen $y$ coordinate. Blue denotes MD and black dashed lines denote CI-NEB results. Adapted from Ref.[79].

Figure 11 summarizes the switching mechanism obtained by mapping the above analyses of trajectories and bond distances onto the $P-E$ loop. Through exchange, 3-coordinated oxygen enters the 4-coordinated configuration, and the direction of its local displacement also changes. In the 4-coordinated state, the local displacement is small, and States 2 and 3 in the figure differ in their orientational state. In switching in the opposite direction, the oxygen returns to a 3-coordinated state. Switching that appears macroscopically as a single hysteresis loop can thus be read as a cycle in which oxygen coordination and orientation change.

FF-MLMD revealed which atomic rearrangement, among the candidate pathways proposed by static calculations, is realized in switching driven at finite temperature. It further captured the asymmetric detours and bond formation that appear along the way. By linking the hysteresis of HZO to oxygen motion, the process responsible for polarization switching could be understood not only through the initial and final structures but also as the bond rearrangement realized during switching.

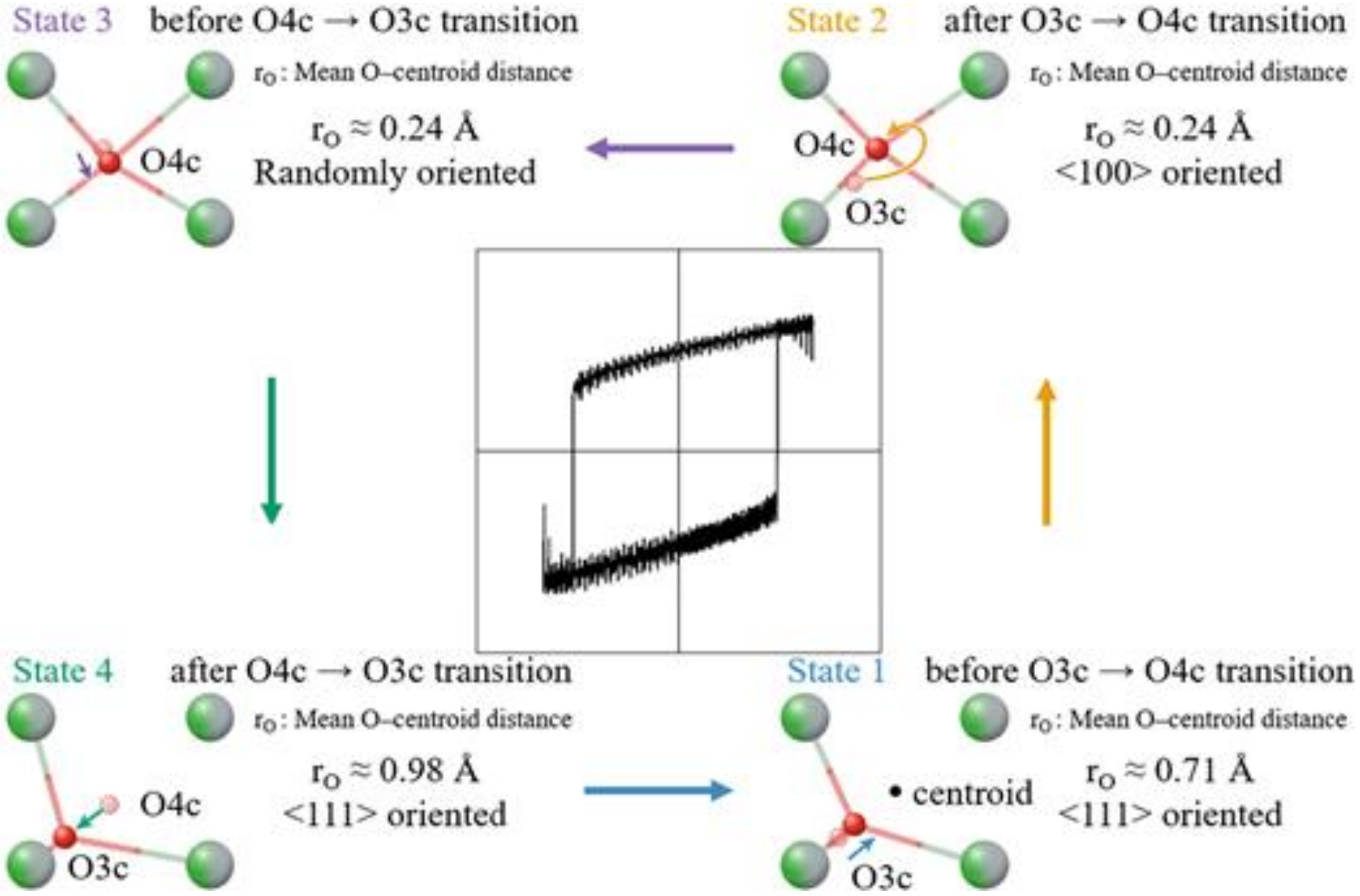

Fig. 11. Cycle of oxygen coordination and local displacement accompanying polarization switching in HZO. The central $P - E$ hysteresis loop and four local oxygen states along its history are shown. States 1 and 4 correspond to O3c states oriented mainly along $\langle 111 \rangle$ directions, while States 2 and 3 correspond to O4c states with $\langle 100 \rangle$ orientation and nearly disordered orientation, respectively. Orange and green arrows indicate O3c→O4c and O4c→O3c exchanges, and purple and blue arrows indicate changes in the local structure along the hysteresis branches between switching events. $r_O$ is the average distance of oxygen from the geometric centroid of the corresponding four-cation cage. Adapted from Ref.[79].

## 4.3 Volume changes of local coordination environments and lattice response

When oxygen exchanges its coordination environment, the surrounding cation arrangement is also deformed. If local structural changes add up in the same direction, they produce a large lattice deformation; if deformations in different regions compensate each other, the change in the crystal as a whole can remain small. Examining this relationship between local motion and macroscopic deformation provides a clue to understanding switching under constraint.

As shown in Fig. 12(a), in the MD of HZO by Sahashi et al., the change in unit-cell volume accompanying switching was approximately 1.7%, and the changes in the lattice lengths along the two directions perpendicular to the polarization axis were both approximately 0.36% or less.[79] Analysis of the cation cage that oxygen enters, shown in Figs. 12(b) and 12(c), revealed expansion on the O4c→O3c side and contraction on the O3c→O4c side within the same switching interval. The figure shows that one cation cage expands while the other contracts. The original work also normalized by the instantaneous cell volume and examined how the local deformations of the two populations partially compensate each other.[79]

Moreover, switching was maintained even in calculations in which the $b$ and $c$ axes perpendicular to the polarization axis were fixed. The coercive field was 8.18 MV/cm, compared with 7.59 MV/cm under full relaxation, an increase of approximately 7.8%.[79] This result directly confirms by FF-MLMD that local coordination exchange can proceed even with the in-plane lattice fixed. This comparison imposes a macroscopic constraint on a defect-free periodic bulk and is distinct from chemical effects of substrates or electrodes. The compensation of local deformations can be understood as one of the atomic-scale factors that enable switching under constraint.

The analyses of fluorite-type $HfO_2$-based ferroelectrics have clarified strain-induced changes in polarization and dielectric response, oxygen coordination exchange during switching, and the relationship between local deformation and lattice response. Examining how oxygen and the lattice move under an electric field made concrete the structural changes that give rise to the electrical response. In the next section on ScAlN, starting from hysteresis loops with systematically varied Sc concentration, we separate the roles of the structure and bonding environment, which change with composition. By combining compositional comparisons with structural control, we examine why the ease of switching changes.

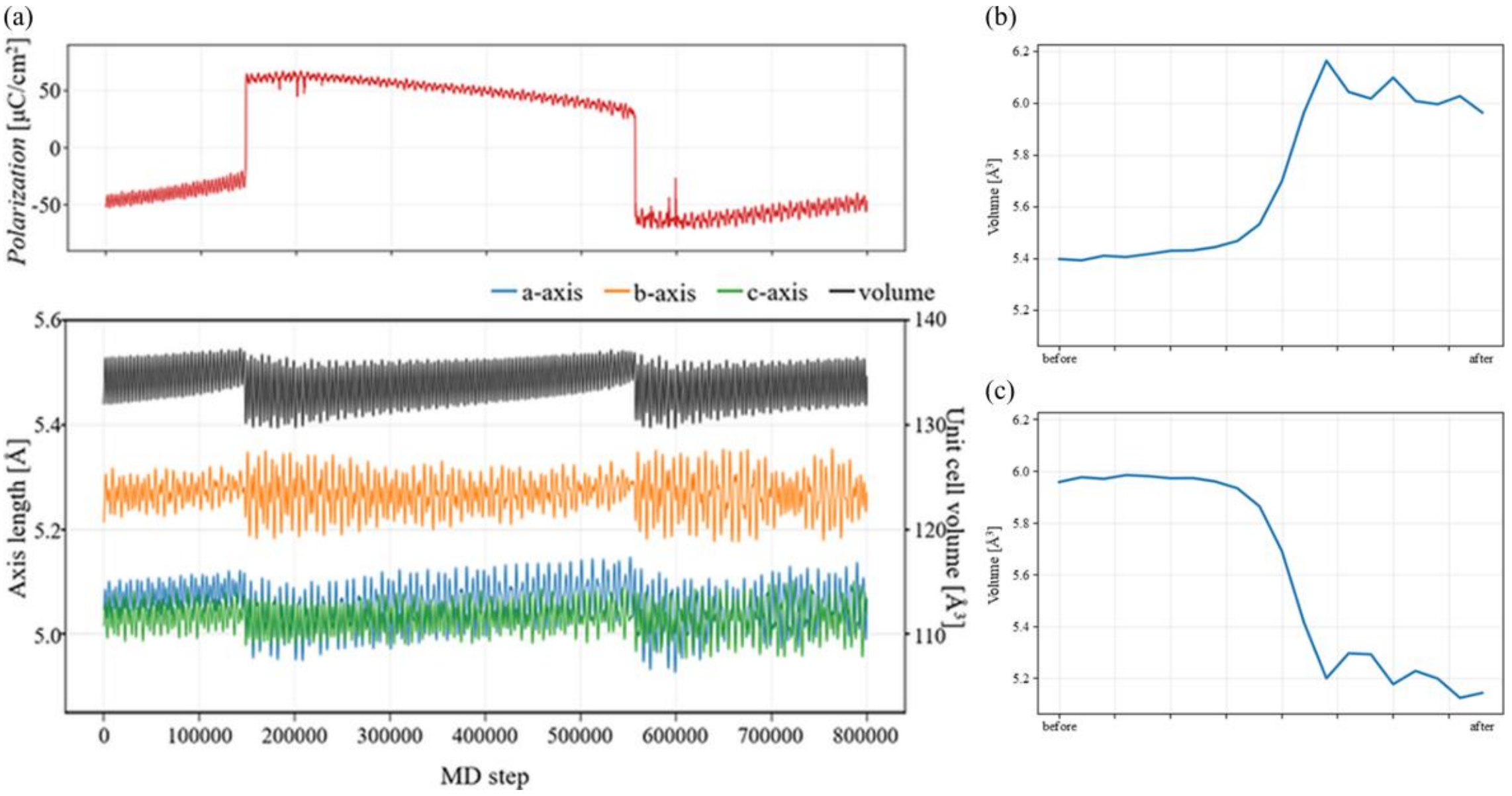

Fig. 12. Macroscopic lattice response and volume changes of cation cages accompanying polarization switching in HZO. (a) Polarization (top) and changes in the $a$, $b$, and $c$ axis lengths and unit-cell volume (bottom) as functions of MD step. In the bottom panel, blue, orange, and green represent the respective axis lengths, and black represents the unit-cell volume plotted on the right axis. Volume changes of the tetrahedron formed by the four cations surrounding oxygen accompanying (b) O4c→O3c and (c) O3c→O4c exchanges. The horizontal axis represents the structural progression from before to after switching. Adapted from Ref.[79].

# 5. Structural and bonding effects and cooperative motion in polarization switching of wurtzite-type ScAlN

In ScAlN, the enhancement of the piezoelectric response by Sc addition[106] was followed by the demonstration of polarization switching,[16] making ferroelectricity in wurtzite-type nitrides an important research subject. In this structure, with its tetrahedral cation–N arrangement, the polarity is reversed by a change in the relative displacement along the $c$ axis. Because increasing Sc changes the structure and the bonding environment simultaneously, interpreting the composition dependence requires relating the two effects to the motion during switching.

Tasnádi et al. explained the piezoelectric response of ScAlN in terms of a flattening of the energy landscape arising from competing structures.[107] Yazawa et al. combined experiment and calculation to show that not only the average lattice shape but also the local chemical environment affects the ferroelectric properties.[108] There have also been studies that investigated switching modes by first-principles MD under electric fields.[32] The starting point of this section is the change in hysteresis whereby both the remanent polarization and the coercive field decrease with increasing Sc. Through successive comparisons, varying strain at fixed composition and varying composition with matched structural parameters, we separate the factors governing these two properties. We then examine static barriers and atomic motion to consider how the bonding environment manifests in the progression of switching.

## 5.1 Separating structural and bonding effects by controlling composition and internal structure

Sahashi et al. used MACE fine-tuned on PBE first-principles data together with Equivar to analyze the $P-E$ hysteresis loops of $Al_{1-x}Sc_xN$ at Sc concentrations $x = 0.125, 0.25, 0.375$.[80] FF-MLMD was performed on a 360-atom supercell at 250 K with the in-plane lattice fixed and relaxation allowed along the $c$ axis. As shown in Fig. 13(a), both the remanent polarization and the coercive field decreased with increasing Sc.

Two changes overlap in this composition dependence. Sc addition increases the internal structural parameter $u$, which characterizes the relative arrangement of cations and N, and also increases the fraction of Sc–N bonds, which are weaker than Al–N bonds. In the wurtzite structure, $u$ is a dimensionless quantity defined as the relative position of the N sublattice with respect to the cation sublattice along the $c$ axis, normalized by the lattice constant $c$. In this section, following the original work,[80] $u$ is estimated from the lattice constants $a$ and $c$ of the hexagonal unit cell, using the relation that follows from assuming equal lengths for the axial bond and the three inclined bonds in the wurtzite coordination geometry.

$$u = \frac{a^2}{3c^2} + \frac{1}{4}. \tag{7}$$

For ideal regular tetrahedral coordination, $u = 3/8$, and an increase in $u$ corresponds to a structural change toward flattening of the coordination.

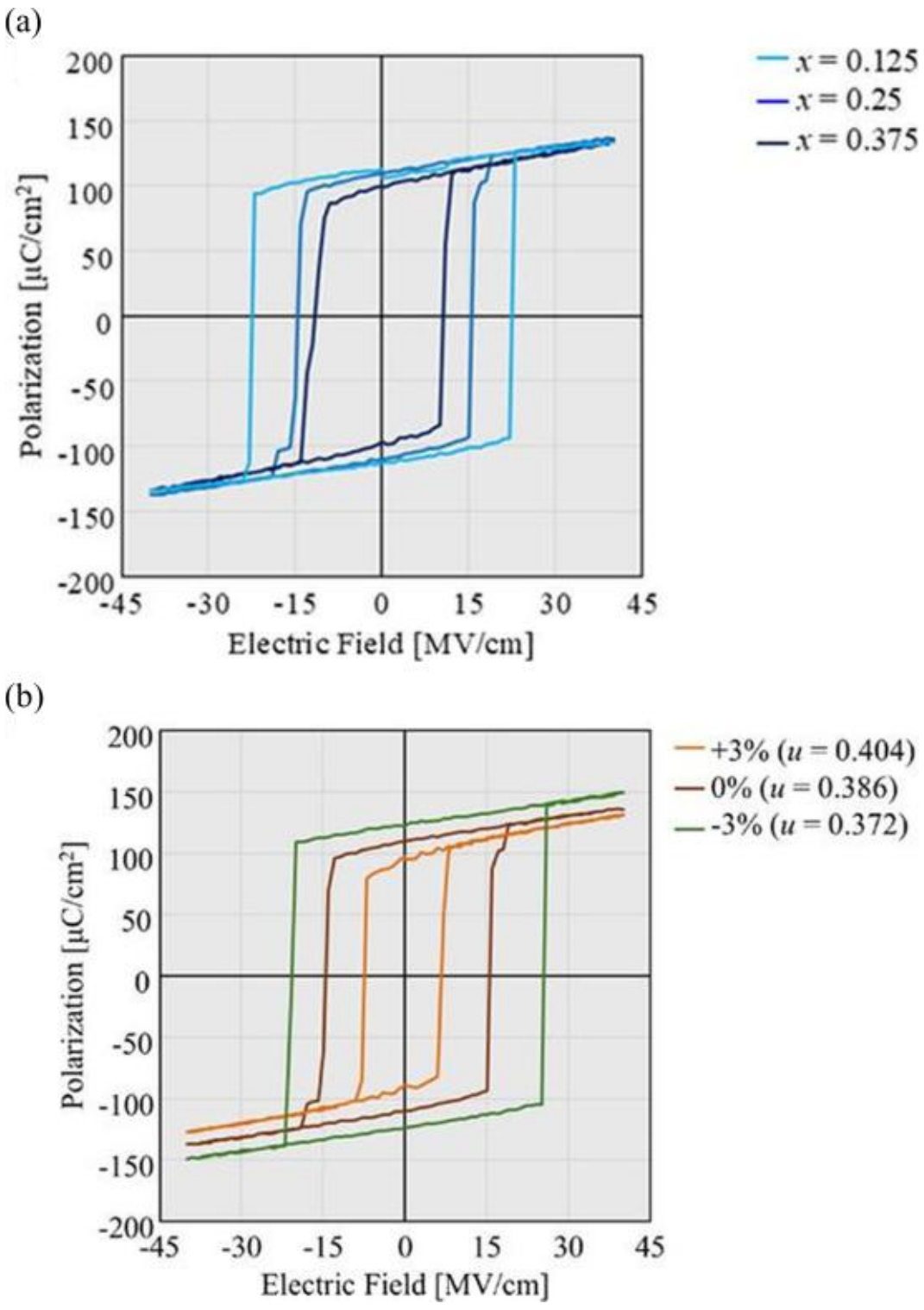

Fig. 13. Changes in the $P-E$ hysteresis loop of ScAlN with composition and in-plane strain. (a) $P-E$ curves at Sc concentrations $x = 0.125, 0.25, 0.375$. Light blue, blue, and navy indicate the respective compositions. (b) $P-E$ curves for $x = 0.25$ with in-plane strains of −3%, 0%, and +3%. Green, brown, and orange correspond to the respective strain conditions, for which the internal structural parameter $u$ is 0.372, 0.386, and 0.404. All results are from FF-MLMD at 250 K. Adapted from Ref.[80].

First, the Sc concentration was fixed at $x = 0.25$, and the structure was controlled by varying the in-plane strain from −3% to +3%.[80] In Fig. 13(b), when $u$ changes with strain, the hysteresis changes even without a change in composition, and both the remanent polarization and the coercive field decrease as $u$ increases. This comparison shows that structural changes alone alter both properties.

Next, the properties of the two series were compared against a common $u$. In Fig. 14(a), the remanent polarization of the series with varied composition and that of the series with varied strain at fixed composition fall on a common relation. In contrast, the coercive-field relations in Fig. 14(b) do not overlap; when the composition was varied, a decrease remained that cannot be explained by structural changes alone.[80] In other words, the composition dependence of the remanent polarization is mainly accounted for by structural changes, whereas the coercive field contains an additional compositional effect.

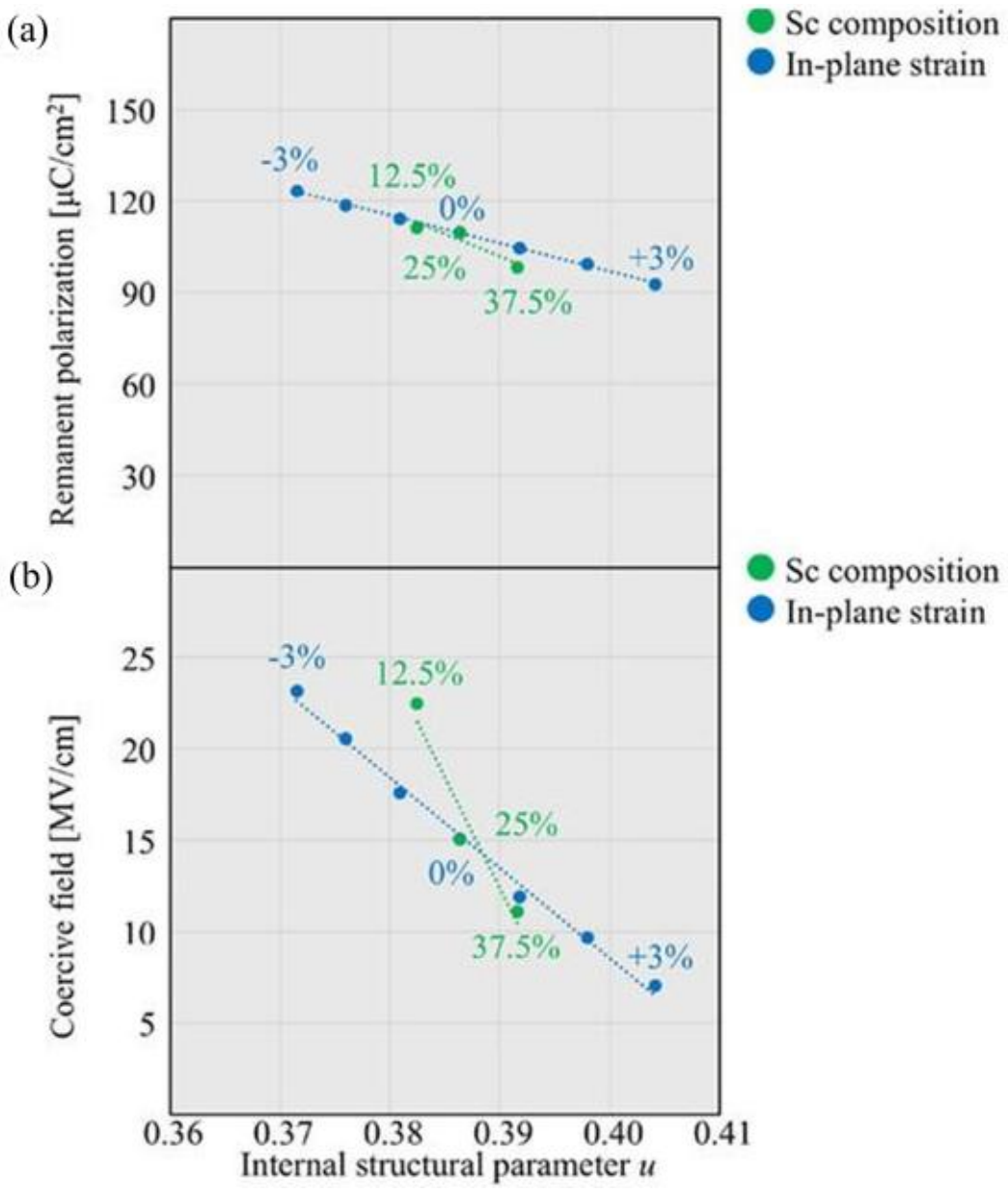

Fig. 14. Comparison of remanent polarization and coercive field of ScAlN using a structural parameter. (a) Remanent polarization and (b) coercive field as functions of the internal structural parameter $u$. Green shows the series with varied Sc concentration, and blue shows the series with varied in-plane strain at $x = 0.25$. The numbers beside each point indicate the Sc concentration or the in-plane strain. Adapted from Ref.[80].

To verify this remaining contribution, the Sc concentration was then varied while the structural parameter was matched so that $u$ was close to 0.386 for each composition, as shown in Fig. 15(a).[80] In the $P-E$ loops in Fig. 15(b), the remanent polarization was nearly constant at approximately 109 $\mu C/cm^2$, whereas the coercive field decreased from 18.54 to 13.82 MV/cm. As a measure of bond strength, −ICOHP was used, that is, the negative of the ICOHP obtained by integrating the crystal orbital Hamilton population (COHP) over the occupied electronic states. Under the same evaluation conditions, a larger −ICOHP is interpreted as stronger bonding. Comparing this index with the coercive field in Fig. 15(c) shows that the decrease in the coercive field corresponds to a decrease in the average bond strength. This comparison with matched structures confirmed that a contribution related to the bonding environment appears in the coercive field.

Combining the comparison at fixed composition with varied structure and the comparison at varied composition with matched structural parameters established that the remanent polarization is governed mainly by structural effects, whereas the coercive field is governed by both the structure and the bonding environment. This points to a materials-design strategy in which the structure is tuned to maintain the remanent polarization while the switching field is modified through the bonding environment. Importantly, FF-MLMD made it possible to manipulate independently the factors that change simultaneously in experiments and to compare their contributions as $P-E$ loops.

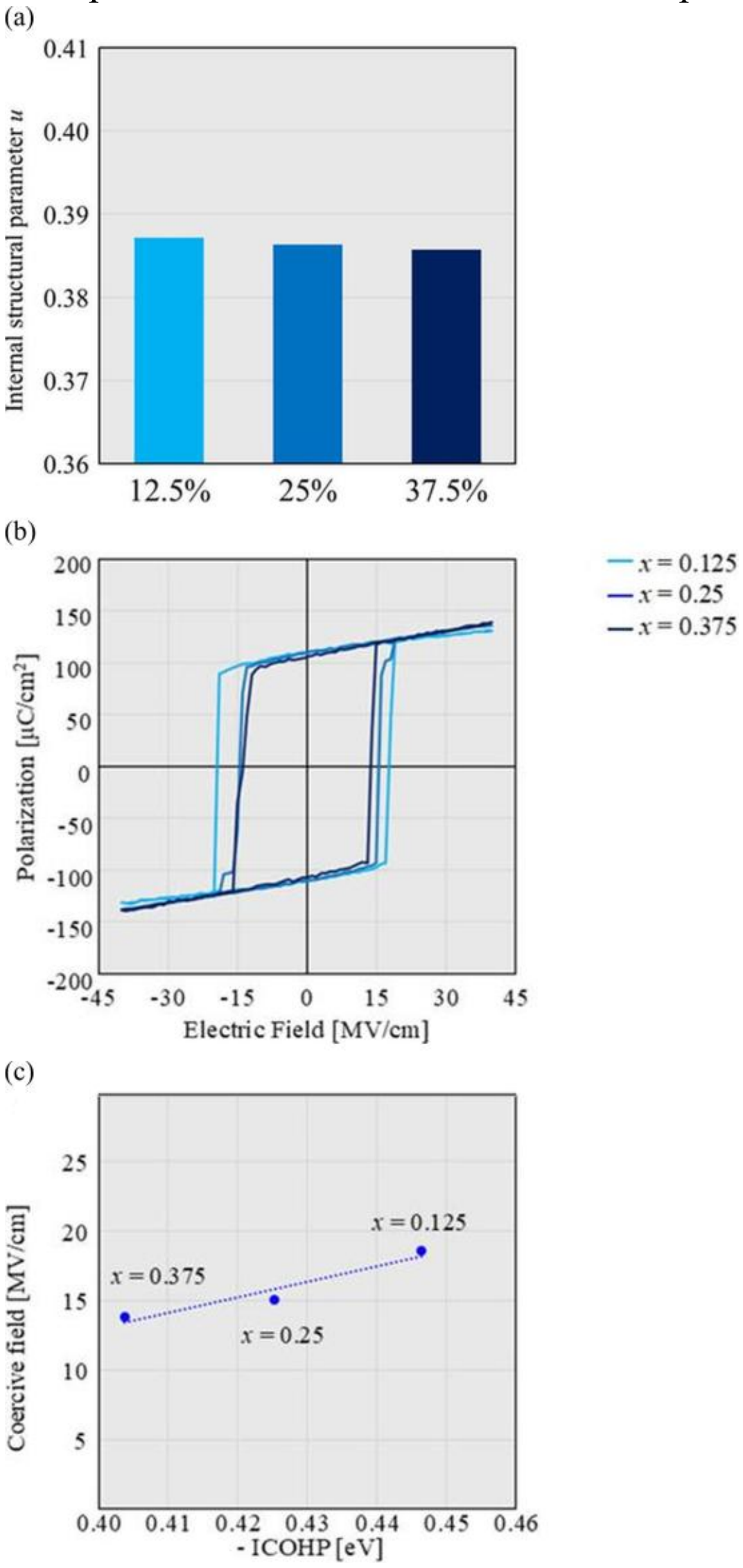

Fig. 15. Composition dependence of ScAlN with nearly matched structural parameters. (a) Internal structural parameter $u$ obtained for structures with Sc concentrations of $x = 0.125, 0.25, 0.375$. (b) Corresponding $P-E$ hysteresis loops. (c) Relationship between the bond-strength measure −ICOHP and the coercive field. The Sc concentration is indicated at each point. Even with nearly matched structural parameters, composition dependence remains in the bond strength and the coercive field. Adapted from Ref.[80].

## 5.2 Composition dependence of static switching barriers and dynamic coercive fields

Comparing NEB switching barriers and MD coercive fields for the same structural series concretely illustrates the difference in the information provided by the two analyses. The former captures the energy landscape along a prescribed pathway, whereas the latter captures the switching realized when the electric field is varied at finite temperature.

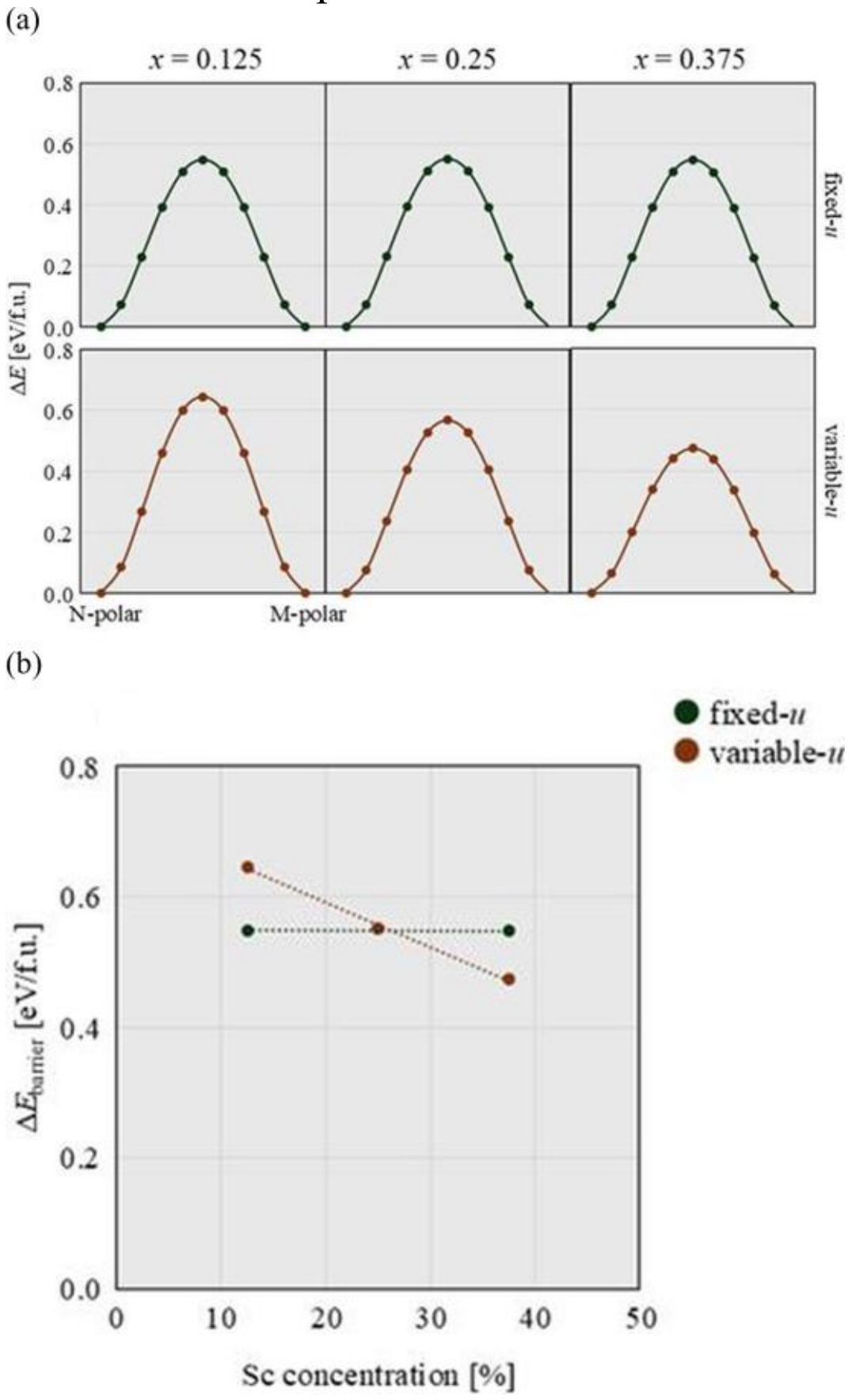

Fig. 16. Effects of structural conditions and composition on the static switching barrier of ScAlN. (a) CI-NEB energy profiles at Sc concentrations $x = 0.125, 0.25, 0.375$. The upper panels show the series with nearly matched internal structural parameter $u$ (fixed-$u$), and the lower panels show the series in which $u$ also changes with composition (variable-$u$). (b) Sc-concentration dependence of the switching barrier for both series. Green corresponds to fixed-$u$ and brown to variable-$u$. Energies are given per formula unit. Adapted from Ref.[80].

Sahashi et al. obtained switching pathways by CI-NEB for the compositional series of the previous subsection and for the series with matched $u$.[80] Figure 16(a) shows the energy change along the pathway, and Fig. 16(b) shows the composition dependence of the barrier. In the ordinary series, in which $u$ also changes with composition, the barrier decreased from approximately 0.65 to 0.47 eV/f.u. with increasing Sc concentration. Here, f.u. denotes the formula unit, and the barrier is the energy per formula unit of ScAlN. In contrast, the barrier of the series with matched $u$ was nearly constant at approximately 0.55 eV/f.u. Nevertheless, the coercive field from FF-MLMD still decreased from 18.54 to 13.82 MV/cm. Comparison with the composition dependence of the MD coercive field shown in Figs. 15(b) and 15(c) of the previous subsection reveals that the static barrier and the dynamic switching field change differently with composition.

This comparison shows that static zero-field barriers of the same height do not guarantee the same electric-field response. The progression of switching involves field driving, thermal fluctuations, local rearrangements, and the response of the surroundings. By combining MD with NEB, which establishes the relationship between structure and barrier, one can pose the question of how differences in the bonding environment manifest in the dynamics of switching. The next subsection focuses on composition-induced changes in displacement correlations and investigates how interatomic cooperativity is involved in switching.

## 5.3 Changes in the local structure around N due to cooperative cation motion

In the previous subsection, the coercive field obtained from FF-MLMD retained a composition dependence even though the static switching barrier became nearly constant when $u$ was matched. To understand the origin of this difference, we examine how the cation arrangement surrounding N deforms during switching.

Sahashi et al. used FF-MLMD at different Sc concentrations to compare the relationships between Sc and the surrounding Al and N atoms in terms of the displacement increments along the $c$ axis at each field step.[109] In Figure 17, the horizontal axis is the displacement increment of Sc, $\Delta z_{\mathrm{Sc}}$, and the vertical axis is the displacement increment of Al or N, $\Delta z_{\mathrm{Al}}, \Delta z_{\mathrm{N}}$. The response of N, shown in the right column, is negatively correlated with that of Sc for all compositions. In contrast, the Sc–Al relationship in the left column has a positive slope at $x = 0.125$, a smaller slope at $x = 0.25$, and a negative slope at $x = 0.375$. The composition-dependent change in cooperative motion thus appears in the relationship between the displacements of different atomic species in response to the same field step.

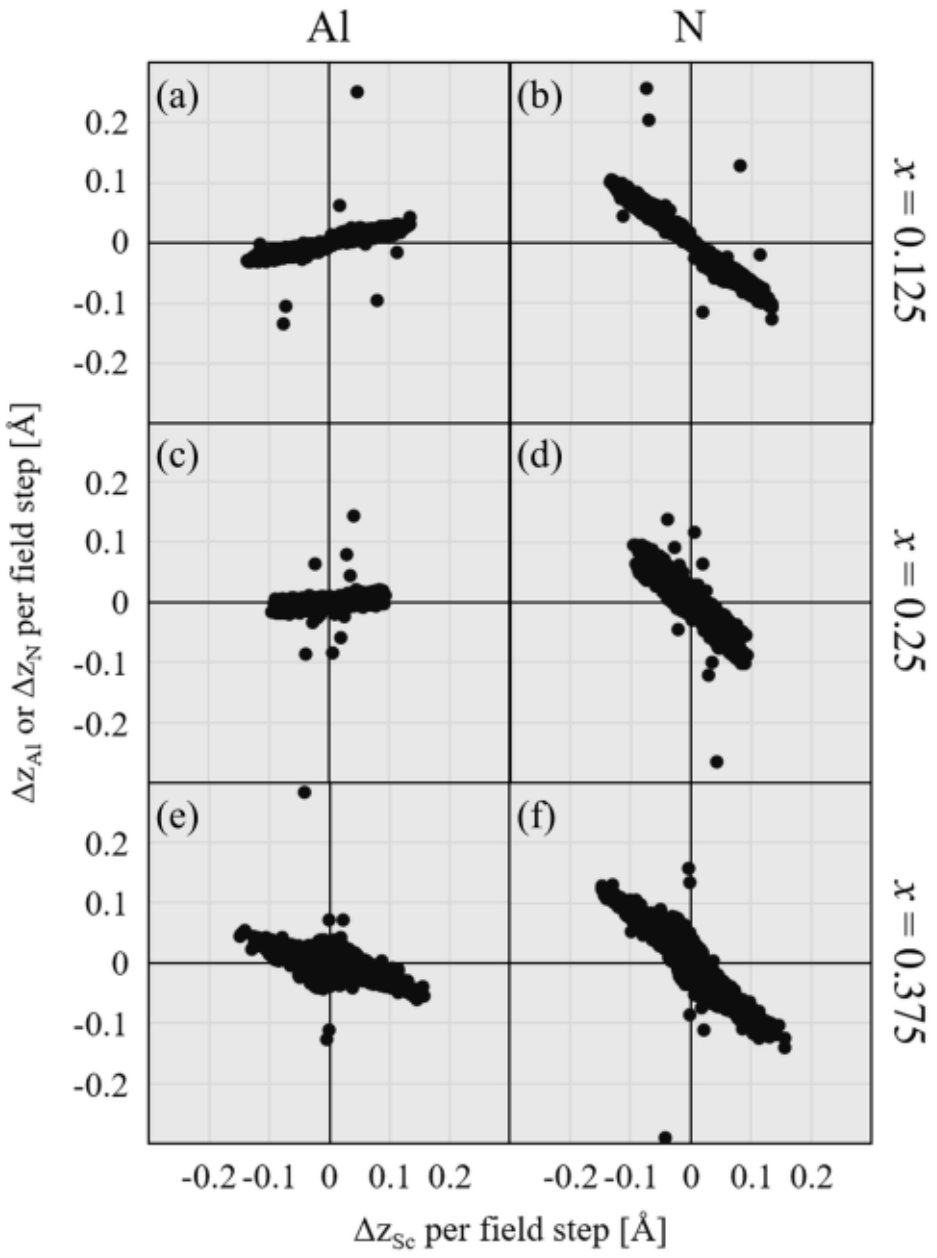

Fig. 17. Displacement correlations between atomic species during polarization switching in ScAlN. Relationship between the displacement increment of Sc along the $c$ axis at each field step, $\Delta z_{\mathrm{Sc}}$, and (a)(c)(e) the displacement increment of Al, $\Delta z_{\mathrm{Al}}$, and (b)(d)(f) the displacement increment of N, $\Delta z_{\mathrm{N}}$. The top (a)(b), middle (c)(d), and bottom (e)(f) rows correspond to Sc concentrations of $x = 0.125, 0.25, 0.375$, respectively. Adapted from Ref.[109].

To isolate the effect of this displacement correlation on the geometry around N, virtual structures were constructed from the actual MD trajectories by reversing only the displacement increments of Al. At each time step, the virtual Al position was defined by Eq. (8), using the immediately preceding actual Al position as the reference.

$$\mathbf{r}_{\mathrm{Al},n}^{\mathrm{virtual}} = \mathbf{r}_{\mathrm{Al},n-1} - \left(\mathbf{r}_{\mathrm{Al},n} - \mathbf{r}_{\mathrm{Al},n-1}\right). \quad (8)$$

Here, $n$ denotes the order of the structures along the trajectory, and $\mathbf{r}_{\mathrm{Al},n}$ and $\mathbf{r}_{\mathrm{Al},n-1}$ are the position vectors of the target Al atom in two consecutive actual structures. $\mathbf{r}_{\mathrm{Al},n}^{\mathrm{virtual}}$ denotes the virtual position obtained by reversing only the displacement increment from the preceding position. The coordinates of Sc and N were kept as in the MD structure at that time step. Focusing on the three cations surrounding the site through which N passes, we compared the solid angle of the cation triangle viewed from N. The solid angle is the angular extent occupied by the triangle formed by the three cations as seen from N, measured in steradians (sr). It is used as a local geometric index that reflects both the shape of the triangle and its distance from N. By contrasting the actual and virtual structures at each time step, we extracted the contribution of the direction of Al motion to this geometry.

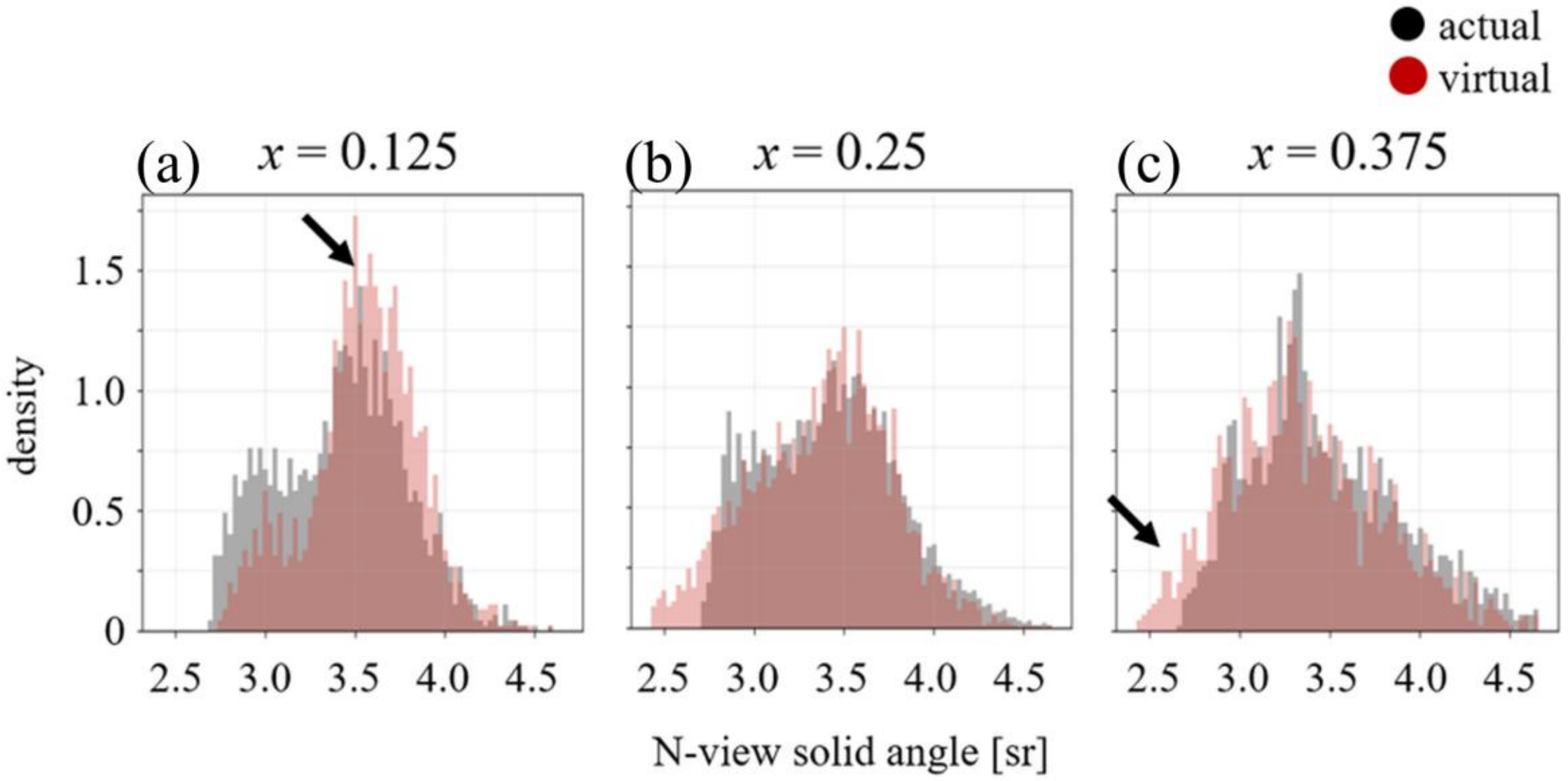

Fig. 18. Distributions of the solid angle around N in the actual and virtual structures of ScAlN. Probability density distributions of the solid angle of the cation triangle viewed from N for (a) $x = 0.125$, (b) $x = 0.25$, and (c) $x = 0.375$. Black indicates the actual MD structures, and red indicates the virtual structures obtained by keeping the Sc and N positions and reversing only the displacement increments of Al. Adapted from Ref.[109].

For the low Sc concentration $x = 0.125$ shown in Fig. 18(a), the mean solid angle was 3.418 sr for the actual structures, smaller than the 3.541 sr for the virtual structures. In contrast, for $x = 0.375$ in Fig. 18(c), the actual and virtual structures gave 3.475 sr and 3.356 sr, respectively, reversing the order. Figure 18(b) shows the comparison for the intermediate composition $x = 0.25$, so that the effect of the direction of Al motion on the geometry around N can be examined across the three compositions. The in-phase motion observed at low Sc concentration acted to decrease the solid angle, whereas the partially out-of-phase motion that emerged at high Sc concentration acted to increase it.

The comparison with the virtual structures linked the sign change in the correlation to a change in the cation gate around N. The out-of-phase motion between cations that emerges at high Sc concentration is associated with a deformation of the surrounding arrangement that accommodates the migration of N. In light of a previous study that demonstrated the importance of the local chemical environment,[108] this can be understood as the difference in bonding environment manifesting itself in the cooperative motion during switching and in the local geometry formed in situ.

These results are summarized in Fig. 19. At low Sc concentration, the cations tend strongly to move in phase, which acts to narrow the cation gate seen from N. At high Sc concentration, partially out-of-phase motion between Sc and Al emerges, and the cation arrangement changes so as to accommodate the migration of N. The effect of Sc addition can thus be understood not only through average structural parameters and bond strength but also as a dynamic mechanism describing how the surroundings move during switching to assist the rearrangement of N.

For ScAlN, comparisons in which composition and structure were varied independently made it possible to separate the factors governing the remanent polarization and the coercive field. Furthermore, starting from a comparison with the static barrier and combining the displacement correlations in MD with a geometric analysis of virtual structures, the ease of switching could be examined in terms of local rearrangements. Beyond providing atomic trajectories, the ability to apply controlled manipulations to those trajectories is another advantage of exploring mechanisms through computation.

FF-MLMD thus linked electrical properties to local orientation and domain growth in BTO, to oxygen coordination exchange and lattice deformation in fluorite-type $HfO_2$-based systems, and to composition-dependent cooperative motion and changes in the arrangement around N in ScAlN. The next section takes up applications to other materials and computational conditions and examines the conditions required to interpret the obtained responses.

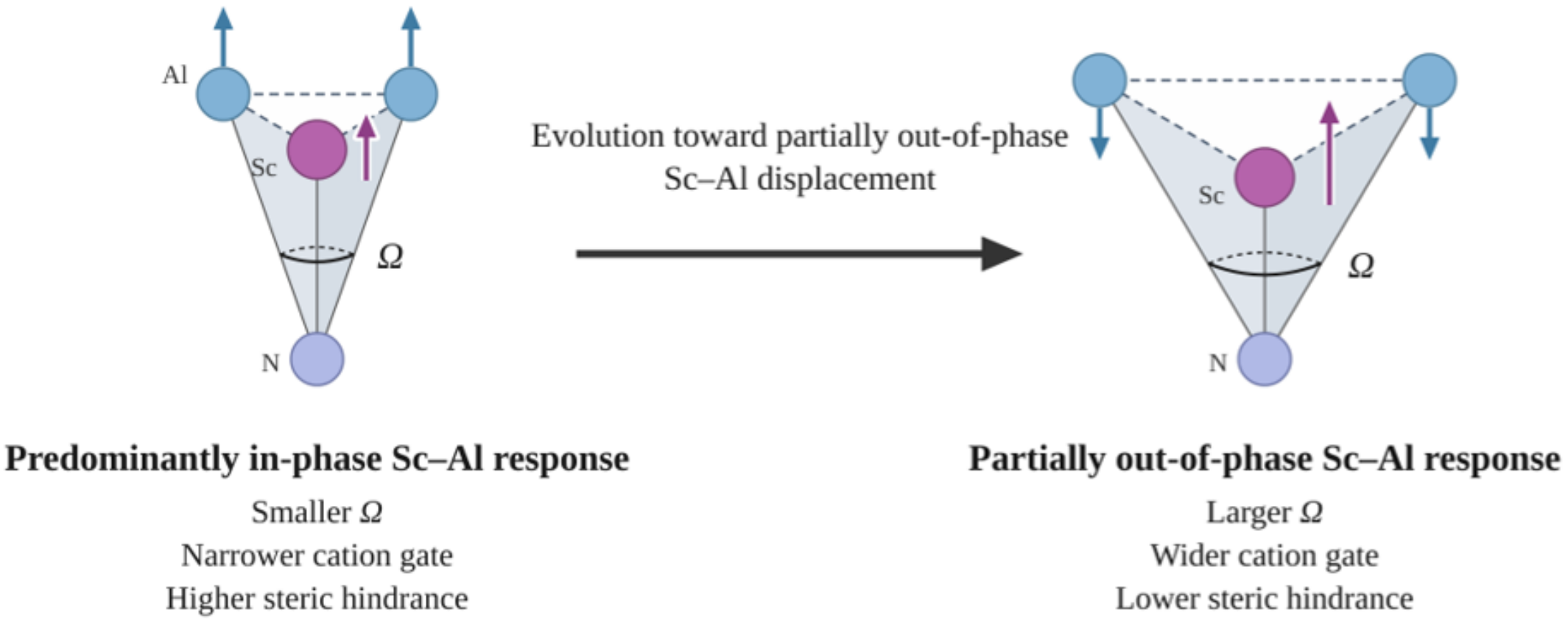

Fig. 19. Effect of Sc–Al cooperative motion on the local geometry around N. Schematic illustrations of the cases in which Sc and Al move mainly in the same direction (in-phase motion, left) and partly in opposite directions (out-of-phase motion, right). Arrows indicate the displacement direction of each cation, and $\Omega$ denotes the solid angle of the cation triangle viewed from N. The schematic illustrates the mechanism by which partially out-of-phase motion forms a local arrangement with a larger solid angle that accommodates the passage of N. Adapted from Ref.[109].

# 6. Lessons from preliminary studies: phase stability and weak polarization responses

In Sects. 3–5, FF-MLMD was used to relate macroscopic polarization responses to atomic motion. To compare computational results quantitatively with experiment, two points must be confirmed. One is whether the calculation keeps the target phase stable in the same temperature range as in experiment; the other is whether the polarization change of interest is sufficiently larger than the fluctuations at finite temperature. The former depends strongly on the accuracy of the first-principles calculations used to generate the training data. For the latter, the magnitude of the response observed experimentally must be weighed against the magnitude of the fluctuations arising in the calculation. In this section, as preliminary studies illustrating the importance of these two points, we take up the electric-field responses of BTO based on LDA and of titanite $CaTiSiO_5$, and describe the lessons learned from them.

In calculations of BTO using an LDA-based model, the tetragonal lattice geometry (such as the c/a ratio) and the dielectric constant under specific computational conditions were close to experimental values. However, the phase-transition temperatures were far below the experimental ones. Consequently, the conditions under which a dielectric constant close to experiment is obtained were limited, in contrast to the $r^2$SCAN-based model (Sect. 3.5), which reproduced the temperature dependence of the dielectric constant across the tetragonal temperature range. For titanite $CaTiSiO_5$, a weak antiferroelectric hysteresis has been reported experimentally, but in our calculations this hysteresis could not be separated from the polarization fluctuations arising in finite-temperature MD. In this section, we present these two examples in which quantitative comparison with experiment remained challenging and, based on them, summarize points to note when comparing the results of FF-MLMD with experiment. Section 6.1 reorganizes previously reported results[81,82] from the perspective of this review, whereas Sect. 6.2 presents unpublished results.

## 6.1 Dielectric response and phase stability of BTO based on LDA

Sahashi et al. evaluated the electric-field response of tetragonal BTO by combining an LDA-based MLFF with a model for predicting BECs.[81] Figures 20(a) and 20(b) show the polarization responses when a weak electric field is applied along the $a$ and $c$ axes of tetragonal BTO, respectively. The relative dielectric constants obtained from the $P-E$ relations were approximately 3604 along the $a$ axis, perpendicular to the polarization axis, and approximately 267 along the $c$ axis, parallel to the polarization axis. The value along the $a$ axis was comparable to the experimental value (approximately 3600) used for comparison in the original paper.[81] For a field along the $a$ axis, a transverse component of polarization can arise as the displacement of Ti relative to the oxygen cage tilts. The ease of change in local orientation discussed in Sect. 3.5 provides a clue to understanding such transverse dielectric responses. For the tetragonal $c/a$ ratio as well, the LDA-based model gave 1.014, closer to the experimental value of 1.010 than the 1.024 obtained with PBEsol, which was used for comparison in the same paper.[81]

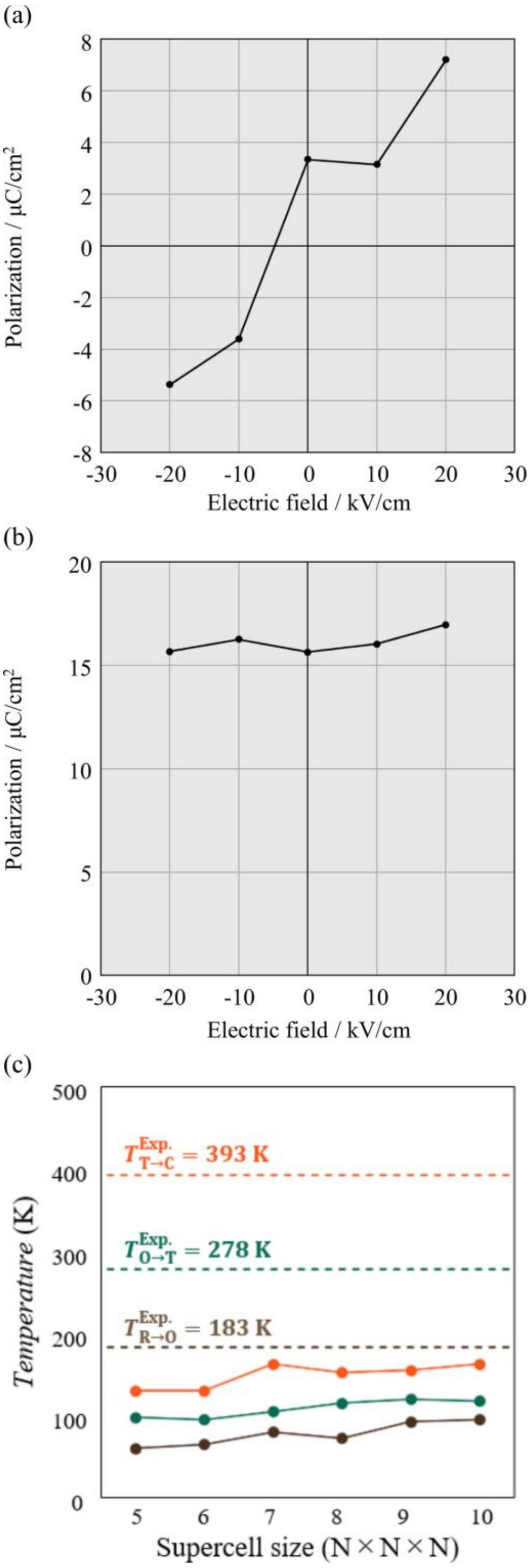

Fig. 20. Dielectric response and phase-transition temperatures of BTO obtained with the LDA-based model. Polarization–electric-field relations when a weak electric field is applied (a) along the $a$ axis and (b) along the $c$ axis of the tetragonal phase. The relative dielectric constant in each direction was obtained from the slope of each curve in the weak-field region. (c) Supercell-size dependence of the phase-transition temperatures obtained with the LDA-based MACE-Field. Solid lines indicate calculated values, and horizontal dashed lines indicate experimental values. R, O, T, and C denote rhombohedral, orthorhombic, tetragonal, and cubic, respectively. (a) and (b) are excerpted from Figs. 5(a) and 5(b) of Ref.[81], and (c) from Supplemental Fig. S1(a) of Ref.[82].

The same study also obtained polarization switching under field sweeps. In the switching calculations, the in-plane $a$ and $b$ axes were fixed and the out-of-plane $c$ axis was allowed to relax, assuming a thin film clamped by a substrate.[81] This boundary condition is meaningful when evaluating the electric-field response of thin films. On the other hand, evaluating the conditions under which the lattice symmetry and polarization direction change with temperature requires validation of the phase-transition temperatures themselves.

In a subsequent study, the phase-transition temperatures were evaluated using MACE-Field separately constructed from the same LDA data.[82] As shown in Fig. 20(c), all three transition temperatures were below the experimental values for all supercell sizes examined. The tetragonal–cubic transition, averaged over the series of supercell sizes, occurred at 148.8 K, below the experimental value of 393 K. The dielectric constant under a small field represents how much the polarization changes with the field within a given phase. In contrast, the phase-transition temperature is determined by the balance between the free energies of different phases. Therefore, even if the tetragonal lattice geometry and dielectric constant are well reproduced, the temperature range in which the tetragonal phase is stable is not necessarily reproduced with the same accuracy. This difference is why the phase-transition temperatures were validated when selecting the model for treating the temperature dependence of the dielectric response in Sect. 3.5.

## 6.2 Electric-field response of titanite $CaTiSiO_5$ and the detection limit of hysteresis

In titanite $CaTiSiO_5$, the Ti displacements in chains of $TiO_6$ octahedra are aligned in opposite directions in adjacent chains, forming an antipolar order. Whereas a nonlinear electric-field response without hysteresis has been reported for the bulk,[110] Taniguchi et al. observed a weak polarization hysteresis accompanied by current peaks in measurements on polycrystalline samples and interpreted it as an antiferroelectric electric-field response.[111] In the polarization curves of that report, the opening between the increasing- and decreasing-field branches is, judging from the figure, on a small scale of approximately 0.1 $\mu C/cm^2$. For thin films, Yang et al. reported a double hysteresis loop at room temperature.[112] We therefore examined whether FF-MLMD can yield a polarization response that serves as a basis for analyzing changes in the antipolar structure from atomic trajectories.

Figure 21 shows the results of sweeping the electric field in the range of ±1 MV/cm. At 250 K, the fluctuations of the instantaneous polarization were large, and no clear double loop was discernible even in the curve smoothed over a field width of 10 kV/cm. To examine whether thermal fluctuations might mask a weak hysteresis, the temperature was lowered to 50 K. At 50 K, the fluctuations of the instantaneous polarization became smaller, but the smoothed response was largely smooth, and no double loop with separated increasing and decreasing sweep branches was observed. With the present field history and observation time, the antiferroelectric response reported experimentally could not be reproduced.

The branch opening observed experimentally is small compared with the fluctuations of the instantaneous polarization in the present trajectories. Because the loop could not be separated even when the fluctuations were reduced by cooling to 50 K, it is difficult to extract a response corresponding to experiment merely by suppressing fluctuations. For comparison with thin-film experiments, matching the mechanical boundary conditions, including in-plane lattice clamping, is one issue to be examined. In addition, by comparing the polarization for each sweep branch and tracking from the trajectories whether the antiparallel Ti displacements are maintained in adjacent $TiO_6$ octahedral chains, electric-field responses that are difficult to discern in macroscopic polarization curves can be examined.

The examples of BTO and titanite provide lessons for relating the results of FF-MLMD to experiment. First, agreement of a single property with experiment does not by itself guarantee the validity of a model. The LDA-based model reproduced the tetragonal lattice geometry and dielectric constant well, but the temperature range in which the tetragonal phase is stable differed greatly from experiment. Before analyzing the electric-field response, it is important to validate quantities related to phase stability, such as phase-transition temperatures, and to confirm which phase the analyzed temperature corresponds to in the calculation. Through this phase stability, the choice of the reference functional also affects the interpretation of the electric-field response.

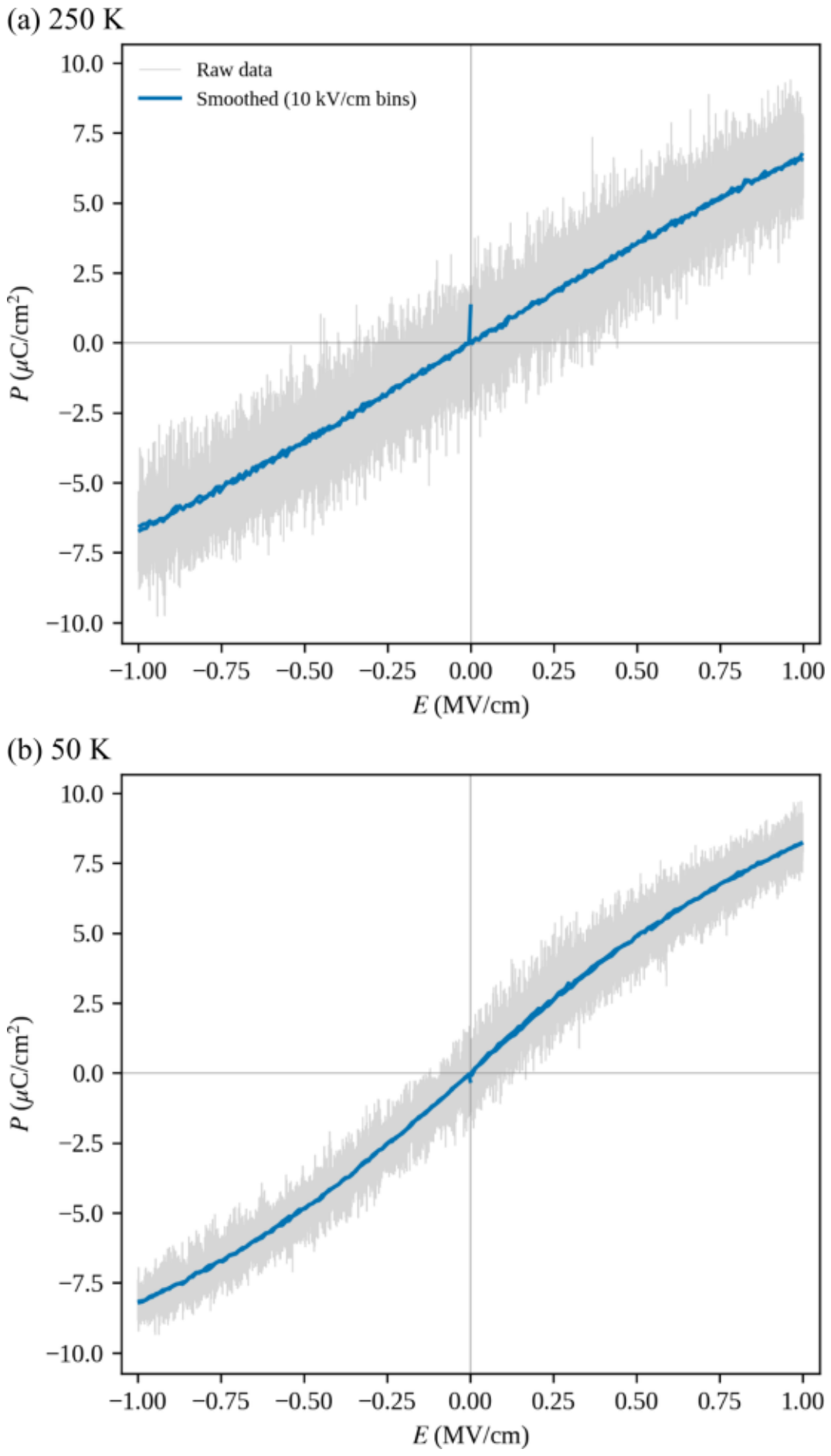

Fig. 21. Polarization–electric-field response of titanite $CaTiSiO_5$ obtained from FF-MLMD calculations at (a) 250 K and (b) 50 K. Gray indicates the instantaneous polarization, and blue indicates the polarization smoothed using bins with a field width of 10 kV/cm. At both temperatures, the electric field was swept in the range of ±1 MV/cm.

Second, when the response observed experimentally is small, it must be estimated in advance whether it can be distinguished from the polarization fluctuations arising in the calculation. For titanite, the hysteresis could not be separated even when the fluctuations were suppressed by cooling. In such cases, in addition to enlarging the supercell size and averaging time and comparing multiple cycles, it is necessary to consider the range of the applied field and the correspondence with experimental boundary conditions, such as those of thin films and polycrystals. Because calculations without defects or interfaces often yield coercive fields exceeding experimental values, whether the field range is sufficient should also be checked. Furthermore, by directly tracking local order, such as the antipolar arrangement, from atomic trajectories rather than relying only on macroscopic polarization curves, it may be possible to capture responses that hardly appear in the curves.

These results are significant in that they make concrete the scope of applicability of the method and the procedures for confirming it. In the next section, building on these validations, we discuss the prospects of extending FF-MLMD to the analysis of a wider variety of materials and to materials design.

# 7. Summary and outlook: field-driven atomic motion as a new gateway to materials research

## 7.1 Atomic mechanisms of electrical responses revealed by FF-MLMD

In this review, we have presented an overview of FF-MLMD, which combines MLFFs with machine learning of electrical responses, together with the insights gained from its application to perovskite-type BTO, fluorite-type $HfO_2$-based systems, and wurtzite-type ScAlN. The common thread of these studies is the idea of relating, within a single calculation, the field-induced change in polarization to the atomic motion that produces it. Each point on a hysteresis loop corresponds to an atomic configuration, and the trajectories connecting them record the onset of switching, the reorganization of local structure, and its propagation to the surroundings. This correspondence has provided concrete clues for understanding electrical properties in terms of atomic motion.

In Sect. 3, the phase transitions and electric-field response of BTO were understood in terms of local polar displacements and their collective ordering. Chen et al. examined the convergence of the phase-transition temperatures with increasing supercell size (Sect. 3.1) and showed two-step switching accompanied by rotation of local polarization under an electric field (Sect. 3.2), a change from homogeneous switching to domain-wall-mediated switching depending on supercell size (Sect. 3.3), and control of switching behavior by stress (Sect. 3.4).[78,96,97] These results show that large supercells are important for treating the spatial extent ranging from local motion to domain formation. Furthermore, Sahashi et al. rationalized the changes in the dielectric constant with temperature and strain in terms of the ease of change in the direction of local displacements rather than their amplitude (Sect. 3.5).[82] By examining the same atomic trajectories from the different perspectives of the switching process and the response to small fields, the local degrees of freedom underlying the electrical response of BTO were made concrete.

In Sect. 4, electrical responses were linked to oxygen rearrangement in fluorite-type $HfO_2$-based ferroelectrics. In the analysis of $HfO_2$ by Chen et al., the hysteresis was related to the structures before and after switching, and strain was shown to change the amount of polarization and the dielectric response differently (Sect. 4.1).[64] In the study of HZO by Sahashi et al., the cooperative exchange between 3- and 4-coordinated oxygen and transient detours were identified from oxygen trajectories and bond lengths under an electric field (Sect. 4.2). Furthermore, the expansion and contraction of cation cages were related to the macroscopic lattice response, and the atomic-scale factors that allow switching to proceed even under macroscopic constraints were examined (Sect. 4.3).[79] Linking polarization and lattice changes to local atomic motion was the insight gained from FF-MLMD.

In Sect. 5, the composition and structure of ScAlN were manipulated independently to isolate the factors that alter the electric-field response. Sahashi et al. combined comparisons in which strain was varied at fixed composition with comparisons in which composition was varied at a matched internal structural parameter, thereby separating the roles of structure and bonding environment in the remanent polarization and coercive field (Sect. 5.1). The finding that the coercive field in MD changes even under conditions where the static switching barrier is nearly constant became the starting point for focusing on the motion itself during switching (Sect. 5.2).[80] The subsequent analysis of displacement correlations between atomic species revealed changes in the cooperative motion of cations with Sc concentration.[109] The comparison with virtual structures introduced in Sect. 5.3 examined the effect of this motion on the local geometry around N and outlined a path to understanding composition-dependent changes in properties through the relationship between a migrating atom and the surrounding ensemble of atoms.

In Sect. 6, we examined the electric-field response of LDA-based BTO and the reproducibility of its phase-transition temperatures. The LDA-based model reproduced the tetragonal lattice geometry and dielectric constant, whereas the phase-transition temperatures were far below experiment, showing that agreement in a single property does not guarantee the validity of a model. For titanite, the weak hysteresis reported experimentally could not be separated from the polarization fluctuations, revealing the need to weigh the magnitude of the response against the fluctuations. For quantitative comparison of FF-MLMD results with experiment, validation of phase stability and estimation of whether the response of interest can be distinguished are important.

These insights were obtained by relating electrical responses to the time evolution of atomic ensembles through FF-MLMD. By tracking local structures appearing midway through polarization changes, spatially extended switching, and cooperative motion across atomic species, and further by varying strain, composition, and constraint conditions, we were able to examine the processes that give rise to differences in response. When connected with the energy landscapes provided by NEB and with the electrical and structural responses obtained experimentally, the resulting trajectories serve as clues for considering mechanisms and testing hypotheses. Extending this analytical approach to more complex samples and unexplored materials is the next step.

## 7.2 Extending FF-MLMD to materials analysis and design

The next step is to capture switching within the material microstructure. The result that the switching mode in BTO changes with supercell size shows that enlarging the computational domain expands the range of physical processes that can be treated.[78] Tracking nucleation from grain and phase boundaries and the propagation and pinning of domain walls would make it possible to examine microstructure-dependent hysteresis from the local structure. For thin films, building on insights into the screening that compensates the surface and interface charges associated with polarization and into the depolarizing field that opposes polarization owing to residual unscreened charges,[113,114] it becomes important to investigate how switching differs between the vicinity of interfaces and the film interior. Furthermore, tracking changes in defect configurations and in phase and domain distributions under repeated field cycling will lead to mechanistic analyses of wake-up, in which the polarization response increases during early field cycling, and of fatigue, in which the response degrades with cycling. Advances in models that treat long-range interactions and charge redistribution[74–76,115] support extension to such electrically inhomogeneous systems.

The experimental correspondence of phase stability and field-induced phase transitions has also been examined for other materials. Motseyko et al. discussed discrepancies between MLFF-MD of $PbZrO_3$ and experiment regarding field-induced phases and electrocaloric responses.[116] Comparing which phases form and how the local structure changes, together with the macroscopic response, is important for relating models to experiment.

In addition to the complexity of material microstructure, the chemical breadth of target materials is also increasing. Ferroelectric switching has been reported in ScGaN[117] and the Al–Ga–Sc–N quaternary system,[118] and the emergence of strain-induced ferroelectricity in $SrTiO_3$[119] and ferroelectricity induced by Mg substitution in ZnO[120] have been demonstrated. This expansion of the materials space increases the number of targets whose functions can be understood through atomic motion and motivates the search for new electric-field responses in unexplored compositions and structures.

As a computational foundation for this expansion, universal models are also advancing toward treating interatomic interactions and electrical responses together. Following the foundation models CHGNet, M3GNet, and MACE-MP-0,[44–46] MatterSim-MT by Yang et al. was proposed as a multitask foundation model that predicts not only energies, forces, and stresses but also BECs and electronic dielectric tensors.[121] In that study, the $P-E$ hysteresis of BTO was calculated by FF-MLMD using the predicted BECs, without additional material-specific fitting. This is an example showing that universal models capable of treating electric-field responses are no longer merely a future prospect but have begun to be applied to concrete analyses. It also points toward evaluating the electric-field responses of unexplored candidates from a common foundation.

In treating electric-field responses across a broad materials space, it is also important to capture the dependence of BECs on structure and bonding.[21,122] Prediction of BEC tensors by Equivar, learning that consistently obtains forces, polarization, and BECs from a field-dependent potential energy, and efforts to learn the electrical responses of inorganic materials broadly also support this trend.[50–52] Combining the achievements of material-specific fine-tuning[47,64,97] with the development of such universal models would allow not only the structural stability of candidates but also their switching pathways and constrained responses under an actually applied electric field to serve as screening criteria.

The perspective of evaluating functions under an electric field from atomic motion is applicable beyond the analysis of ferroelectrics. Relevant phenomena include those in which the coupling between electric fields and atomic motion gives rise to function, such as dielectric relaxation in insulating solids, electromechanical responses, and field-induced structural changes. Ionics is one example. Ma et al. used an MLFF and BECs obtained from first-principles calculations to show that repeated field-driven polarization switching in $HfO_2$ can promote oxygen-ion transport.[57] Shimizu et al. combined an MLFF with learned BECs to analyze Li migration under an electric field in crystalline and amorphous $Li_3PO_4$.[123] Choi et al. used an MLFF and a Bader charge prediction model to show that Li-ion transport at grain boundaries in $Li_2O$ changes depending on the field direction.[124] Combining these approaches with formulations that track trajectories across periodic boundaries and cumulative charge transport would extend the analysis from local rearrangements to long-range transport. By developing models suited to the electrical responses and boundary conditions of each material, the processes by which an electric field moves atoms and that motion leads to function could be examined across materials fields.

Calculations that compare and evaluate such diverse electric-field responses also lead to materials design, in which unreported compositions and crystal structures are proposed on the basis of desired functions. The targets of inverse design are not limited to ferroelectrics but extend to inorganic materials with desired properties. As a method for generating candidates, MatterGen by Zeni et al. enabled the generation of inorganic crystals conditioned on properties.[125] Okuda et al. have further proposed MatterGen-$e^-$, which incorporates local electronic information,[126] and MatTM, which is based on Difference Transition Matching.[127] Takahara et al. have likewise reported a model that generates crystal structures from target properties[128] and MatAgent, which iterates structure generation and property evaluation through reasoning by a large language model.[129] Such efforts that connect candidate proposal and evaluation provide an interface for incorporating electric-field responses into materials design.

Connecting such inverse design with FF-MLMD would allow evaluation to encompass not only the stability and finite-temperature behavior of candidates but also the processes by which their functions are realized under an electric field. Feeding indices of local structure and cooperative motion obtained from trajectories back into candidate generation would open a path to proposing new materials guided by the atomic motion responsible for function. Linking proposal by generative models, dynamic functional evaluation by FF-MLMD, and verification by synthesis and measurement is the next step toward realizing designed materials with the desired electric-field responses.

To develop analyses with such broadened targets and objectives into a form that can be verified between computation and experiment, a research infrastructure for sharing models, data, and analysis procedures is important. Publishing training data for energies, forces, and BECs, together with field histories, boundary conditions, and trajectory analysis methods, and validating them along with the reproducibility of physical phenomena will facilitate application to different materials.[86,87,89,130,131] Within the integration of computation, measurement, and informatics discussed by Mizoguchi,[47] FF-MLMD can also play the role of testing mechanistic hypotheses by comparing computed atomic motion with in situ measurements and spectroscopy.

The appeal of FF-MLMD lies in its ability not only to obtain the response of a material to an applied electric field but also to investigate, from the trajectories of all atoms, the process by which that response arises. The insights presented in this review were obtained by following this correspondence for atomic ensembles at finite temperature and comparing them under varied conditions. The trajectories contain the rearrangements occurring midway through switching and the processes by which surrounding atoms assist the motion, from which the factors that alter properties can be explored. Furthermore, if this understanding is fed back into subsequent computational conditions and candidate structures, the observation of atomic motion will lead to the verification of mechanisms and to materials design. By applying an electric field and tracking how the atoms move, one can find in that motion the origin of function and the potential for new materials. It is hoped that this analysis will be connected with experiments and first-principles calculations and utilized for a wider range of materials and phenomena.

## Acknowledgments

This study was supported by the Ministry of Education, Culture, Sports, Science and Technology (MEXT, 26K22608, 26K01205, 25K24645). P.-Y.C. acknowledges support from JST SPRING (Grant No. JPMJSP2108). The computations were performed using resources provided by Genkai, the Research Institute for Information Technology, Kyushu University.

# References

1) IEA, *Key Questions on Energy and AI* (IEA, Paris, 2026).
2) M. Horowitz, in *2014 IEEE International Solid-State Circuits Conference Digest of Technical Papers (ISSCC)* (2014) p. 10.
3) G. Indiveri and S.-C. Liu, Proc. IEEE **103** [8], 1379 (2015).
4) D. Ielmini and H.-S. P. Wong, Nat. Electron. **1** [6], 333 (2018).
5) J. F. Scott and C. A. Paz de Araujo, Science **246** [4936], 1400 (1989).
6) O. Auciello, J. F. Scott and R. Ramesh, Phys. Today **51** [7], 22 (1998).
7) J. F. Scott, Science (1979). **315** [5814], 954 (2007).
8) M. Dawber, K. M. Rabe and J. F. Scott, Rev. Mod. Phys. **77** [4], 1083 (2005).
9) V. Garcia, S. Fusil, K. Bouzehouane, S. Enouz-Vedrenne, N. D. Mathur, A. Barthélémy and M. Bibes, Nature **460** [7251], 81 (2009).
10) A. Chanthbouala, V. Garcia, R. O. Cherifi, K. Bouzehouane, S. Fusil, X. Moya, S. Xavier, H. Yamada, C. Deranlot, N. D. Mathur, M. Bibes, A. Barthélémy and J. Grollier, Nat. Mater. **11** [10], 860 (2012).
11) M. Jerry, P.-Y. Chen, J. Zhang, P. Sharma, K. Ni, S. Yu and S. Datta, in *2017 IEEE International Electron Devices Meeting (IEDM)* (2017) p. 6.2.1.
12) M. Martemucci, F. Rummens, Y. Malot, T. Hirtzlin, O. Guille, S. Martin, C. Carabasse, A. F. Vincent, S. Saïghi, L. Grenouillet, D. Querlioz and E. Vianello, Nat. Electron. **8** [10], 921 (2025).
13) T. S. Böscke, J. Müller, D. Bräuhaus, U. Schröder and U. Böttger, Appl. Phys. Lett. **99** [10], 102903 (2011).
14) J. Müller, T. S. Böscke, U. Schröder, S. Mueller, D. Bräuhaus, U. Böttger, L. Frey and T. Mikolajick, Nano Lett. **12** [8], 4318 (2012).
15) J. Müller, T. S. Böscke, D. Bräuhaus, U. Schröder, U. Böttger, J. Sundqvist, P. Kücher, T. Mikolajick and L. Frey, Appl. Phys. Lett. **99** [11], 112901 (2011).
16) S. Fichtner, N. Wolff, F. Lofink, L. Kienle and B. Wagner, J. Appl. Phys. **125** [11], 114103 (2019).
17) K.-H. Kim, I. Karpov, R. H. Olsson and D. Jariwala, Nat. Nanotechnol. **18** [5], 422 (2023).
18) M. A. Husanu and D. G. Popescu, Adv. Phys. Res. **4** [11], e00107 (2025).
19) Y. Shi, R. Wang, Z. Zhong, Y. Wu, S. Liu, L. Si and R. He, Mater. Genome Eng. Adv. **3** [2], e70012 (2025).
20) R. E. Cohen, Nature **358** [6382], 136 (1992).
21) Ph. Ghosez, J.-P. Michenaud and X. Gonze, Phys. Rev. B **58** [10], 6224 (1998).
22) R. D. King-Smith and D. Vanderbilt, Phys. Rev. B **47** [3], 1651 (1993).
23) R. Resta, Rev. Mod. Phys. **66** [3], 899 (1994).
24) W. J. Merz, Phys. Rev. **95** [3], 690 (1954).
25) A. K. Tagantsev, I. Stolichnov, N. Setter, J. S. Cross and M. Tsukada, Phys. Rev. B **66** [21], 214109 (2002).
26) B. Jiang, Y. Bai, W. Chu, Y. Su and L. Qiao, Appl. Phys. Lett. **93** [15], 152905 (2008).
27) J. Huang, J. Li, X. Guo, T. Wen, D. J. Srolovitz, Z. Chen, Z. Chen and S. Liu, Phys. Rev. Lett. **136** [2], 026801 (2026).
28) G. Henkelman, B. P. Uberuaga and H. Jónsson, J. Chem. Phys. **113** [22], 9901 (2000).
29) G. Henkelman and H. Jónsson, J. Chem. Phys. **113** [22], 9978 (2000).
30) C. Ludt, D. C. Meyer and M. Zschornak, Materials **17** [5], 1023 (2024).
31) P. Fan, Y. K. Zhang, Q. Yang, J. Jiang, L. M. Jiang, M. Liao and Y. C. Zhou, J. Phys. Chem. C **123** [35], 21743 (2019).
32) A. Krishnamoorthy, S. C. Tiwari, A. Nakano, R. K. Kalia and P. Vashishta, Nanotechnology **32** [49], 49LT02 (2021).
33) J. Behler and M. Parrinello, Phys. Rev. Lett. **98** [14], 146401 (2007).
34) A. P. Bartók, M. C. Payne, R. Kondor and G. Csányi, Phys. Rev. Lett. **104** [13], 136403 (2010).
35) L. Zhang, J. Han, H. Wang, R. Car and W. E, Phys. Rev. Lett. **120** [14], 143001 (2018).
36) A. P. Bartók, R. Kondor and G. Csányi, Phys. Rev. B **87** [18], 184115 (2013).
37) F. Musil, A. Grisafi, A. P. Bartók, C. Ortner, G. Csányi and M. Ceriotti, Chem. Rev. **121** [16], 9759 (2021).
38) K. T. Schütt, H. E. Sauceda, P.-J. Kindermans, A. Tkatchenko and K.-R. Müller, J. Chem. Phys. **148** [24], 241722 (2018).

39) S. Batzner, A. Musaelian, L. Sun, M. Geiger, J. P. Mailoa, M. Kornbluth, N. Molinari, T. E. Smidt and B. Kozinsky, Nat. Commun. **13** [1], 2453 (2022).

40) D. P. Kovács, I. Batatia, E. S. Arany and G. Csányi, J. Chem. Phys. **159** [4], 044118 (2023).

41) V. L. Deringer, A. P. Bartók, N. Bernstein, D. M. Wilkins, M. Ceriotti and G. Csányi, Chem. Rev. **121** [16], 10073 (2021).

42) O. T. Unke, S. Chmiela, H. E. Sauceda, M. Gastegger, I. Poltavsky, K. T. Schütt, A. Tkatchenko and K.-R. Müller, Chem. Rev. **121** [16], 10142 (2021).

43) J. Behler, J. Chem. Phys. **145** [17], 170901 (2016).

44) B. Deng, P. Zhong, K. Jun, J. Riebesell, K. Han, C. J. Bartel and G. Ceder, Nat. Mach. Intell. **5** [9], 1031 (2023).

45) C. Chen and S. P. Ong, Nat. Comput. Sci. **2** [11], 718 (2022).

46) I. Batatia, P. Benner, Y. Chiang, A. M. Elena, D. P. Kovács, J. Riebesell, X. R. Advincula, M. Asta, M. Avaylon, W. J. Baldwin, F. Berger, N. Bernstein, A. Bhowmik, F. Bigi, S. M. Blau, V. Cărare, M. Ceriotti, S. Chong, J. P. Darby, S. De, F. Della Pia, V. L. Deringer, R. Elijošius, Z. El-Machachi, E. Fako, F. Falcioni, A. C. Ferrari, J. L. A. Gardner, M. J. Gawkowski, A. Genreith-Schriever, J. George, R. E. A. Goodall, J. Grandel, C. P. Grey, P. Grigorev, S. Han, W. Handley, H. H. Heenen, K. Hermansson, C. H. Ho, S. Hofmann, C. Holm, J. Jaafar, K. S. Jakob, H. Jung, V. Kapil, A. D. Kaplan, N. Karimitari, J. R. Kermode, P. Kourtis, N. Kroupa, J. Kullgren, M. C. Kuner, D. Kuryla, G. Liepuoniute, C. Lin, J. T. Margraf, I.-B. Magdău, A. Michaelides, J. H. Moore, A. A. Naik, S. P. Niblett, S. W. Norwood, N. O’Neill, C. Ortner, K. A. Persson, K. Reuter, A. S. Rosen, L. A. M. Rosset, L. L. Schaaf, C. Schran, B. X. Shi, E. Sivonxay, T. K. Stenczel, C. Sutton, V. Svahn, T. D. Swinburne, J. Tilly, C. van der Oord, S. Vargas, E. Varga-Umbrich, T. Vegge, M. Vondrák, Y. Wang, W. C. Witt, T. Wolf, F. Zills and G. Csányi, J. Chem. Phys. **163** [18], 184110 (2025).

47) T. Mizoguchi, J. Ceram. Soc. Jpn. **133** [12], 713 (2025).

48) X. Gonze and C. Lee, Phys. Rev. B **55** [16], 10355 (1997).

49) A. Grisafi, D. M. Wilkins, G. Csányi and M. Ceriotti, Phys. Rev. Lett. **120** [3], 036002 (2018).

50) A. Kutana, K. Shimizu, S. Watanabe and R. Asahi, Sci. Rep. **15** [1], 16719 (2025).

51) S. Falletta, A. Cepellotti, A. Johansson, C. W. Tan, M. L. Descoteaux, A. Musaelian, C. J. Owen and B. Kozinsky, Nat. Commun. **16** [1], 4031 (2025).

52) B. A. A. Martin, A. M. Ganose, V. Kapil, T. Li and K. T. Butler, PRX Intelligence **1** [1], 013006 (2026).

53) T. M. Linker, K. Nomura, S. Fukushima, R. K. Kalia, A. Krishnamoorthy, A. Nakano, K. Shimamura, F. Shimojo and P. Vashishta, Nano Lett. **23** [16], 7456 (2023).

54) Y. Feng, M. Zhu, R. Jiang, Y. Wang, Y. Tang, Y. Zhu and X. Ma, Adv. Sci. **13** [13], e17897 (2026).

55) P. Zhong, D. Kim, D. S. King and B. Cheng, npj Comput. Mater. **11** [1], 384 (2025).

56) E. Stocco, C. Carbogno and M. Rossi, npj Comput. Mater. **11** [1], 304 (2025).

57) L. Ma, J. Wu, T. Zhu, Y. Huang, Q. Lu and S. Liu, Phys. Rev. Lett. **131** [25], 256801 (2023).

58) T. Zhu, L. Ma, X. Duan, S. Deng and S. Liu, Phys. Rev. Lett. **134** [5], 056802 (2025).

59) J. Yang, J. Wu, J. Li, C. Zhou, Y. Sun, Z. Chen and S. Liu, Phys. Rev. X **15** [2], 021042 (2025).

60) W. Zhong, D. Vanderbilt and K. M. Rabe, Phys. Rev. B **52** [9], 6301 (1995).

61) J. Paul, T. Nishimatsu, Y. Kawazoe and U. V. Waghmare, Phys. Rev. B **80** [2], 024107 (2009).

62) W. Zhong, D. Vanderbilt and K. M. Rabe, Phys. Rev. Lett. **73** [13], 1861 (1994).

63) V. Boddu, F. Endres and P. Steinmann, Sci. Rep. **7** [1], 806 (2017).

64) P.-Y. Chen and T. Mizoguchi, Mater. Today Electron. **17**, 100228 (2026).

65) R. Jinnouchi, F. Karsai and G. Kresse, Phys. Rev. B **100** [1], 014105 (2019).

66) L. Zhang, D.-Y. Lin, H. Wang, R. Car and W. E, Phys. Rev. Mater. **3** [2], 023804 (2019).

67) G. Kresse and J. Furthmüller, Phys. Rev. B **54** [16], 11169 (1996).

68) P. E. Blöchl, Phys. Rev. B **50** [24], 17953 (1994).

69) J. P. Perdew and A. Zunger, Phys. Rev. B **23** [10], 5048 (1981).

70) J. P. Perdew, A. Ruzsinszky, G. I. Csonka, O. A. Vydrov, G. E. Scuseria, L. A. Constantin, X. Zhou and K. Burke, Phys. Rev. Lett. **100** [13], 136406 (2008).

71) J. W. Furness, A. D. Kaplan, J. Ning, J. P. Perdew and J. Sun, J. Phys. Chem. Lett. **11** [19], 8208 (2020).

72) S. Baroni, S. de Gironcoli, A. Dal Corso and P. Giannozzi, Rev. Mod. Phys. **73** [2], 515 (2001).

73) I. Souza, J. Íñiguez and D. Vanderbilt, Phys. Rev. Lett. **89** [11], 117602 (2002).

74) T. W. Ko, J. A. Finkler, S. Goedecker and J. Behler, Nat. Commun. **12** [1], 398 (2021).

75) B. Cheng, npj Comput. Mater. **11** [1], 80 (2025).

76) D. S. King, D. Kim, P. Zhong and B. Cheng, Nat. Commun. **16** [1], 8763 (2025).

77) P.-Y. Chen and T. Mizoguchi, APL Mach. Learn. **4** [3], 036101 (2026).

78) P.-Y. Chen and T. Mizoguchi, Phys. Rev. B **114** [13], 134312 (2026).

79) R. Sahashi, P.-Y. Chen and T. Mizoguchi, ACS Appl. Electron. Mater. **8** [21], 9657 (2026).

80) R. Sahashi, P.-Y. Chen and T. Mizoguchi, APL Mater. **14** [6], 061104 (2026).

81) R. Sahashi, P.-Y. Chen and T. Mizoguchi, J. Ceram. Soc. Jpn. **134** [7], 431 (2026).

82) R. Sahashi, P.-Y. Chen and T. Mizoguchi, arXiv 2609.07219 (2026).

83) S. Nosé, J. Chem. Phys. **81** [1], 511 (1984).

84) W. G. Hoover, Phys. Rev. A **31** [3], 1695 (1985).

85) M. Parrinello and A. Rahman, J. Appl. Phys. **52** [12], 7182 (1981).

86) A. Hjorth Larsen, J. Jørgen Mortensen, J. Blomqvist, I. E. Castelli, R. Christensen, M. Dułak, J. Friis, M. N. Groves, B. Hammer, C. Hargus, E. D. Hermes, P. C. Jennings, P. Bjerre Jensen, J. Kermode, J. R. Kitchin, E. Leonhard Kolsbjerg, J. Kubal, K. Kaasbjerg, S. Lysgaard, J. Bergmann Maronsson, T. Maxson, T. Olsen, L. Pastewka, A. Peterson, C. Rostgaard, J. Schiøtz, O. Schütt, M. Strange, K. S. Thygesen, T. Vegge, L. Vilhelmsen, M. Walter, Z. Zeng and K. W. Jacobsen, J. Phys.: Condens. Matter **29** [27], 273002 (2017).

87) H. Wang, L. Zhang, J. Han and W. E, Comput. Phys. Commun. **228**, 178 (2018).

88) M. Ceriotti, J. More and D. E. Manolopoulos, Comput. Phys. Commun. **185** [3], 1019 (2014).

89) V. Kapil, M. Rossi, O. Marsalek, R. Petraglia, Y. Litman, T. Spura, B. Cheng, A. Cuzzocrea, R. H. Meißner, D. M. Wilkins, B. A. Helfrecht, P. Juda, S. P. Bienvenue, W. Fang, J. Kessler, I. Poltavsky, S. Vandenbrande, J. Wieme, C. Corminboeuf, T. D. Kühne, D. E. Manolopoulos, T. E. Markland, J. O. Richardson, A. Tkatchenko, G. A. Tribello, V. Van Speybroeck and M. Ceriotti, Comput. Phys. Commun. **236**, 214 (2019).

90) R. Comes, M. Lambert and A. Guinier, Solid State Commun. **6** [10], 715 (1968).

91) B. Zalar, V. V. Laguta and R. Blinc, Phys. Rev. Lett. **90** [3], 037601 (2003).

92) M. S. Senn, D. A. Keen, T. C. A. Lucas, J. A. Hriljac and A. L. Goodwin, Phys. Rev. Lett. **116** [20], 207602 (2016).

93) W. Cochran, Adv. Phys. **9** [36], 387 (1960).

94) R. H. Lyddane, R. G. Sachs and E. Teller, Phys. Rev. **59** [8], 673 (1941).

95) X. Y. Li, Q. Yang, J. X. Cao, L. Z. Sun, Q. X. Peng, Y. C. Zhou and R. X. Zhang, J. Phys. Chem. C **122** [5], 3091 (2018).

96) P.-Y. Chen and T. Mizoguchi, Mater. Des. **265**, 115851 (2026).

97) P.-Y. Chen, K. Shibata and T. Mizoguchi, APL Mach. Learn. **3** [3], 036115 (2025).

98) N. A. Pertsev, A. G. Zembilgotov and A. K. Tagantsev, Phys. Rev. Lett. **80** [9], 1988 (1998).

99) K. J. Choi, M. Biegalski, Y. L. Li, A. Sharan, J. Schubert, R. Uecker, P. Reiche, Y. B. Chen, X. Q. Pan, V. Gopalan, L.-Q. Chen, D. G. Schlom and C. B. Eom, Science (1979). **306** [5698], 1005 (2004).

100) L. Gigli, M. Veit, M. Kotiuga, G. Pizzi, N. Marzari and M. Ceriotti, npj Comput. Mater. **8** [1], 209 (2022).

101) T. D. Huan, V. Sharma, G. A. Rossetti and R. Ramprasad, Phys. Rev. B **90** [6], 064111 (2014).

102) X. Sang, E. D. Grimley, T. Schenk, U. Schroeder and J. M. LeBeau, Appl. Phys. Lett. **106** [16], 162905 (2015).

103) J. Wu, Y. Zhang, L. Zhang and S. Liu, Phys. Rev. B **103** [2], 024108 (2021).

104) H. Cheng, P. Jiao, J. Wang, M. Qing, Y. Deng, J.-M. Liu, L. Bellaiche, D. Wu and Y. Yang, Nat. Commun. **15** [1], 394 (2024).

105) X. Mu, Y. Wu, B. Zeng, J. Jiang, Y. Zhou, L. Yin, M. Liao and Q. Yang, npj Comput. Mater. **11** [1], 126 (2025).

106) M. Akiyama, T. Kamohara, K. Kano, A. Teshigahara, Y. Takeuchi and N. Kawahara, Adv. Mater. **21** [5], 593 (2009).

107) F. Tasnádi, B. Alling, C. Höglund, G.

Wingqvist, J. Birch, L. Hultman and I. A. Abrikosov, Phys. Rev. Lett. **104** [13], 137601 (2010).

108) K. Yazawa, J. S. Mangum, P. Gorai, G. L. Brennecka and A. Zakutayev, J. Mater. Chem. C **10** [46], 17557 (2022).

109) R. Sahashi, P.-Y. Chen and T. Mizoguchi, arXiv 2603.18710 (2026).

110) T. Murata, T. Asaka and S. Hirose, J. Am. Ceram. Soc. **104** [11], 5794 (2021).

111) H. Taniguchi, T. Watanabe, T. Kuwano, A. Nakano, Y. Sato, M. Hagiwara, H. Yokota and K. Deguchi, ACS Nano **18** [22], 14523 (2024).

112) W. Yang, T. Kuwano, H. Taniguchi and S. Yasui, Adv. Electron. Mater. **12** [8], e00546 (2026).

113) J. Junquera and P. Ghosez, Nature **422** [6931], 506 (2003).

114) D. D. Fong, G. B. Stephenson, S. K. Streiffer, J. A. Eastman, O. Auciello, P. H. Fuoss and C. Thompson, Science (1979). **304** [5677], 1650 (2004).

115) D. Kim and B. Cheng, J. Chem. Phys. **164** [6], 060901 (2026).

116) A. V. Motseyko, S. A. Guda, D. Mukherjee, R. G. Burkovsky and N. V. Ter-Oganessian, Phys. Rev. B **112** [21], 214115 (2025).

117) D. Wang, P. Wang, B. Wang and Z. Mi, Appl. Phys. Lett. **119** [11], 111902 (2021).

118) S. Yang, D. Wang, M. M. H. Tanim, D. Wang and Z. Mi, Appl. Phys. Lett. **124** [19], 193501 (2024).

119) J. H. Haeni, P. Irvin, W. Chang, R. Uecker, P. Reiche, Y. L. Li, S. Choudhury, W. Tian, M. E. Hawley, B. Craigo, A. K. Tagantsev, X. Q. Pan, S. K. Streiffer, L. Q. Chen, S. W. Kirchoefer, J. Levy and D. G. Schlom, Nature **430** [7001], 758 (2004).

120) K. Ferri, S. Bachu, W. Zhu, M. Imperatore, J. Hayden, N. Alem, N. Giebink, S. Trolier-McKinstry and J.-P. Maria, J. Appl. Phys. **130** [4], 044101 (2021).

121) H. Yang, X. Liu, C. Hu, Y. Zhou, Y. Shi, C. Liu, J. Tan, J. Li, G. Li, Q. Wang, Y. Zhu, Z. Chen, S. Chen, F. Thiemann, C. Zeni, M. Horton, R. Pinsler, A. Fowler, D. Zügner, T. Xie, L. Sun, Y. Chen, L. Kong, Y. Bai, D. Gunceler, F. Noé, H. Hao and Z. Lu, arXiv 2605.07927 (2026).

122) Ph. Ghosez, X. Gonze, Ph. Lambin and J.-P. Michenaud, Phys. Rev. B **51** [10], 6765 (1995).

123) K. Shimizu, R. Otsuka, M. Hara, E. Minamitani and S. Watanabe, Sci. Technol. Adv. Mater.: Methods **3** [1], 2253135 (2023).

124) Y. Choi, P.-Y. Chen, T. Sugiura and T. Mizoguchi, arXiv 2611.17679 (2026).

125) C. Zeni, R. Pinsler, D. Zügner, A. Fowler, M. Horton, X. Fu, Z. Wang, A. Shysheya, J. Crabbé, S. Ueda, R. Sordillo, L. Sun, J. Smith, B. Nguyen, H. Schulz, S. Lewis, C.-W. Huang, Z. Lu, Y. Zhou, H. Yang, H. Hao, J. Li, C. Yang, W. Li, R. Tomioka and T. Xie, Nature **639** [8055], 624 (2025).

126) I. Okuda, I. Takahara and T. Mizoguchi, npj Comput. Mater. **12** [1], 332 (2026).

127) I. Okuda, I. Takahara, and T. Mizoguchi, "Difference Transition Matching for Crystal Structure Generation," AI4Mat Workshop at NeurIPS 2026 (2026), https://neurips.cc/virtual/2026/loc/sydney/167813.

128) I. Takahara, K. Shibata and T. Mizoguchi, arXiv 2406.09263 (2024).

129) I. Takahara, T. Mizoguchi and B. Liu, Cell Rep. Phys. Sci. **6** [12], 103019 (2025).

130) The PLUMED consortium, Nat. Methods **16** [8], 670 (2019).

131) J. D. Morrow, J. L. A. Gardner and V. L. Deringer, J. Chem. Phys. **158** [12], 121501 (2023).